# Flocks or fleets? A controller-identifiability envelope for inferring control from sky video

Volkan Duran (1), Omer Eldadi (2), and Abraham Loeb (3)

1. Department of Psychology, Iğdır University, 76000 Iğdır, Türkiye
2. Galileo Project, Harvard University, 60 Garden Street, Cambridge, MA, USA
3. Galileo Project, Harvard University, 60 Garden Street, Cambridge, MA, USA

## Abstract

The aim of this work is to find out whether video of objects in the sky can show how a group of them is controlled, a question raised by the Search for Extraterrestrial Artificial Intelligence (SETAI). Our method sets four conditions that a recording must meet before birds, drones that follow a pre-written flight plan and machines that learn can be told apart: the delay of each response must be measurable, members must be located in three dimensions so that neighbours can be identified, the recording must include situations in which these controllers behave differently, and the fixed-rule model used for comparison must be declared in advance. We test each condition on data in which the controller is known. The data come from the Galileo Observatory in Las Vegas, where we compare infrared video of birds with a choreographed show of several hundred drones over the Las Vegas Sphere, and from public datasets on simulated mosquito swarms, jackdaw and chimney-swift flocks, bat pairs and honeybees. We conclude that alignment does not separate birds from drones, since both flew in highly aligned groups, whereas wingbeat flicker identified the birds. A single camera preserved the alignment of jackdaw flocks but changed 30% of nearest neighbours, so flock interactions require triangulation from several cameras. Repeated identical disturbances can make a fixed script look like learning. Neither Galileo recording can yet be assessed for control, because the cameras are too far apart to triangulate bird flocks; a closely spaced triangle of cameras is needed.

## 1. Introduction

The Search for Extraterrestrial Artificial Intelligence (SETAI) asks two questions about an anomalous object: is it technological, and if so, what controls it? The first is ranked on the 0–10 Loeb Scale (Eldadi et al., 2025); Loeb (2026a, 2026b) set out the second as a research program. Duran, Eldadi and Loeb (2026) proposed two tools for the second question. An evidence gate (E1–E6) checks that an object has been located, that ordinary explanations such as birds or aircraft have been tested and that the data can be traced to their source. A four-level SETAI Control Scale (C0–C3) then grades the evidence about control, from C0, where control cannot be assessed, to C3, where the evidence favours a controller that updates its behaviour from experience. Each grade is judged against three reference hypotheses: biological direction (B), as in a flock of birds; scripted automation (S), as in a drone light show that follows a pre-written flight plan; and adaptive autonomy (A), as in a machine that changes its rules with experience. Timing and operating-envelope tests (T1–T2) can exclude biological limits, and a disruption–response test (T3) compares a controller that updates after a disturbance with a fixed-rule model of declared complexity. Each grade also carries an origin flag (T, terrestrial; U, undetermined; X, extrasolar). The interstellar objects 1I/‘Oumuamua and 3I/ATLAS are extrasolar (X) but remain at C0 because neither has yet shown behaviour that responds to its surroundings. Objects near Earth present the reverse situation: groups of them can be filmed in motion, but their origin is undetermined or terrestrial. This paper addresses the near-Earth case. Table 1 lists the elements of the framework used here.

**Table 1.** Elements of the SETAI framework used in this study.

| Element | Operational definition | Status or calibration in this study |
| --- | --- | --- |
| Evidence gate, E1–E6 | E2, E3 and E4 ≥ 3 must support localisation, confounder exclusion and provenance before control is assessed | Galileo birds: E3 verified (3.37–10.03 Hz flicker + silhouette); E2 remains below threshold. Random-view and 3D stereo-error tests quantify the claim boundary |
| C0 | Control not assessable because the gate or contingent-behaviour requirement is unmet | Galileo birds and Sphere drone show: single-view records without an unscheduled labelled input (parallel to ISOs 1I and 3I having origin X without contingent behaviour) |
| C1–C2 | Contingent control observed; C2 additionally excludes biological bounds (T1/T2) at the stated level and window | Not reached in Galileo records |
| C3 | C2, plus T3 favouring an updating model over a fixed-rule model of declared complexity; E5 and E6 ≥ 3. Proposed here: transfer to withheld perturbation types and a parameter that changes with past error | Not reached; requires withheld perturbation transfer and protection against the BIC adaptation mirage |
| Timing: temporal resolvability ($R_t$) | The response delay can be measured: the ratio $\Delta\tau / \sigma_\tau(u, \sigma_c, W)$ resolves the chosen response at apparent speed $u = v/(R\theta)$ | Honeybee sustained-lag positive control (≥ 85.6% recovery at 5 px $s^{-1}$; no detections with a mismatched stimulus) versus abrupt-onset failure (182–544 ms bird error at 10–50 px $s^{-1}$) |
| Neighbour structure: topological resolvability ($R_{top}$) | Neighbours and the order of turning survive the camera views and the stereo depth error $\sigma_\parallel/\sigma_\perp \approx R/B$ | Random-view jackdaw (NN retention 0.700) and bat (40.9% reversed/unresolved) challenges; swift 3D tolerance $\sigma_\perp \le 0.115\ d_{NN}$ ($0.064\ d_{NN}$ at 3× depth error) |
| Coverage ($R_{int} = V_{rule}, E_{ext}$) | Visits to the states where the rules differ ($V_{rule}$) and visits caused by a labelled disturbance ($E_{ext}$) are reported separately for the region $\Omega_{rule}$ | Mosquito encounters test visitation only; planned drone obstacles show fixed-feedback reorganisation. Full T3 excitation is not tested. |
| Comparison model: comparator capacity ($R_c$) | Fixed-rule family and state bound $k_{max}$ declared before testing, plus out-of-distribution transfer | Finite replay; bounded-model power; BIC/AIC and prior-sensitive Bayes-factor/LOO checks (Supplementary Table S11) |

B, biological direction; S, scripted automation; A, adaptive autonomy. These are reference hypotheses rather than mutually exclusive physical categories. Each assigned level is accompanied by the origin flag and the four-coordinate identifiability profile ($R_t$, $R_{top}$, $R_{int}$, $R_c$), which are explained later in this section and defined in Section 2.

The aim of this work is to find out what a video recording must contain before it can show how a group of flying objects is controlled, and to apply that test to birds and drones filmed by the Galileo Observatory in Las Vegas. The question arises because very different controllers can produce similar motion. Birds in a flock turn together because each bird reacts to its neighbours. The drones of a light show turn together because each follows its own part of a pre-written flight plan. An autonomous drone swarm may follow fixed local rules or change them with experience. Duran, Eldadi and Loeb (2026, Section 6.1) proposed calibrating the framework on terrestrial groups whose control is known before applying it to unidentified objects: bird flocks and human teams for biological direction, pre-programmed drone light shows for scripted automation and autonomous drone swarms for decentralised machine control. This paper takes that step for birds and drones, and Figure 1 gives an overview of the study.

Human teams add a further form of coordination. Interactive team cognition describes teams by role differentiation, in which members perform different but interdependent actions toward a shared goal (Cooke et al., 2013); in the Apollo 11 powered descent, flight controllers on Earth held go/no-go authority, the commander chose the landing site and the fixed-rule guidance computer recovered from the 1202 and 1201 program alarms by restarting and shedding low-priority tasks (Eldadi et al., 2026;

Duran, Eldadi, & Loeb, 2026). None of the datasets analysed here measures role differentiation, so we do not treat a rearrangement of members' positions as evidence of adaptive control.

Our method is to state four conditions that a recording must meet before such controllers can be told apart, and to test each condition on data in which the controller is known. The first condition is timing: if one member turns and a neighbour follows 100 ms later, the video must resolve that delay (temporal resolvability, $R_t$). The second is neighbour structure: the recording must show which members are neighbours and which of them moves first (topological resolvability, $R_{top}$). This is where distance enters (Figure 1b, c). A single camera records the direction to each object but not its distance, so two birds that appear side by side may be many metres apart along the line of sight, and the apparent leader can change with the viewing angle. Neighbours can therefore be identified only from three-dimensional positions, obtained by triangulating the same object from two or more cameras. Distance would also give size and speed, but these do not reveal how a group is controlled; here it is needed to know which members are close to each other and which one responds first. The third condition is coverage: the recording must contain the situations in which the candidate controllers behave differently, such as close encounters or an unplanned disturbance ($R_{int}$). The fourth is the comparison model: the fixed-rule model with which a learning controller is compared must be declared in advance, so that a flexible script is not mistaken for learning (comparator capacity, $R_c$). We call the set of observing conditions under which all four requirements are met the controller-identifiability envelope. Section 2 gives the formal argument, and Table 1 links each condition to the SETAI framework.

The data come from two sources. The first is the Galileo Observatory near Las Vegas, which films the sky with uncooled long-wave infrared (LWIR) cameras. During commissioning, its Dalek array of eight FLIR Boson 640 cameras reconstructed about 500,000 airborne trajectories, mostly of birds and aircraft (Dominé et al., 2025). The observatory runs three camera sites, 2.0 and 10.1 km apart, and triangulates objects seen from more than one of them (Loeb et al., 2026). We use five published clips of birds, one of which shows three birds flying together, and a recording of a choreographed light show of several hundred drones, made by the unit at the Las Vegas Sphere. Haqq-Misra et al. (2026) found brightness modulation at 3.4–10.0 Hz in the five bird clips and at 7.1–7.9 Hz in a declassified military video, both within the range of avian wingbeat frequencies (Pennycuick, 2001; Bruderer et al., 2010). Identifying the birds is part of confounder testing (E3) and comes before any question about control. The birds represent biological direction and the drone show scripted automation, so together they ask whether Galileo video can separate these two controllers. The second source is public data with known controllers, each used to test one condition: simulated mosquito swarms with a collision-avoidance rule switched off or on (coverage), three-dimensional tracks of jackdaw flocks and bat pairs viewed from random directions (neighbours and leader–follower order), honeybees following a programmed visual stimulus (timing) and simulated responses of a fixed five-state script (the comparison model). Chimney-swift flocks are used to calculate how precisely birds must be located in three dimensions, and outdoor autonomous drone swarms and pigeons pursued by a robotic falcon provide context.

We conclude that neither Galileo recording can yet be assessed for control, and we identify what is missing. Wingbeat flicker identifies the birds, but alignment and the order in which members start to move do not separate birds from drones. In the reference data, a known local rule appeared only in rare close encounters, not in swarm averages; a single camera kept the alignment of a flock but not its neighbours or its leader–follower order; a sustained, known stimulus could be timed in Galileo-like noise, whereas the start of a brief disturbance could not; and a fixed script given the same disturbance repeatedly often looked like a learning controller. Separating birds from drones by how they are controlled will require triangulated positions and unplanned, labelled disturbances. With sites kilometres apart, a flock seen from two sites is too distant and too faint for this, so a closely spaced triangle of cameras is needed. The pigeon analysis and the detailed image analyses are in the Supplementary material.

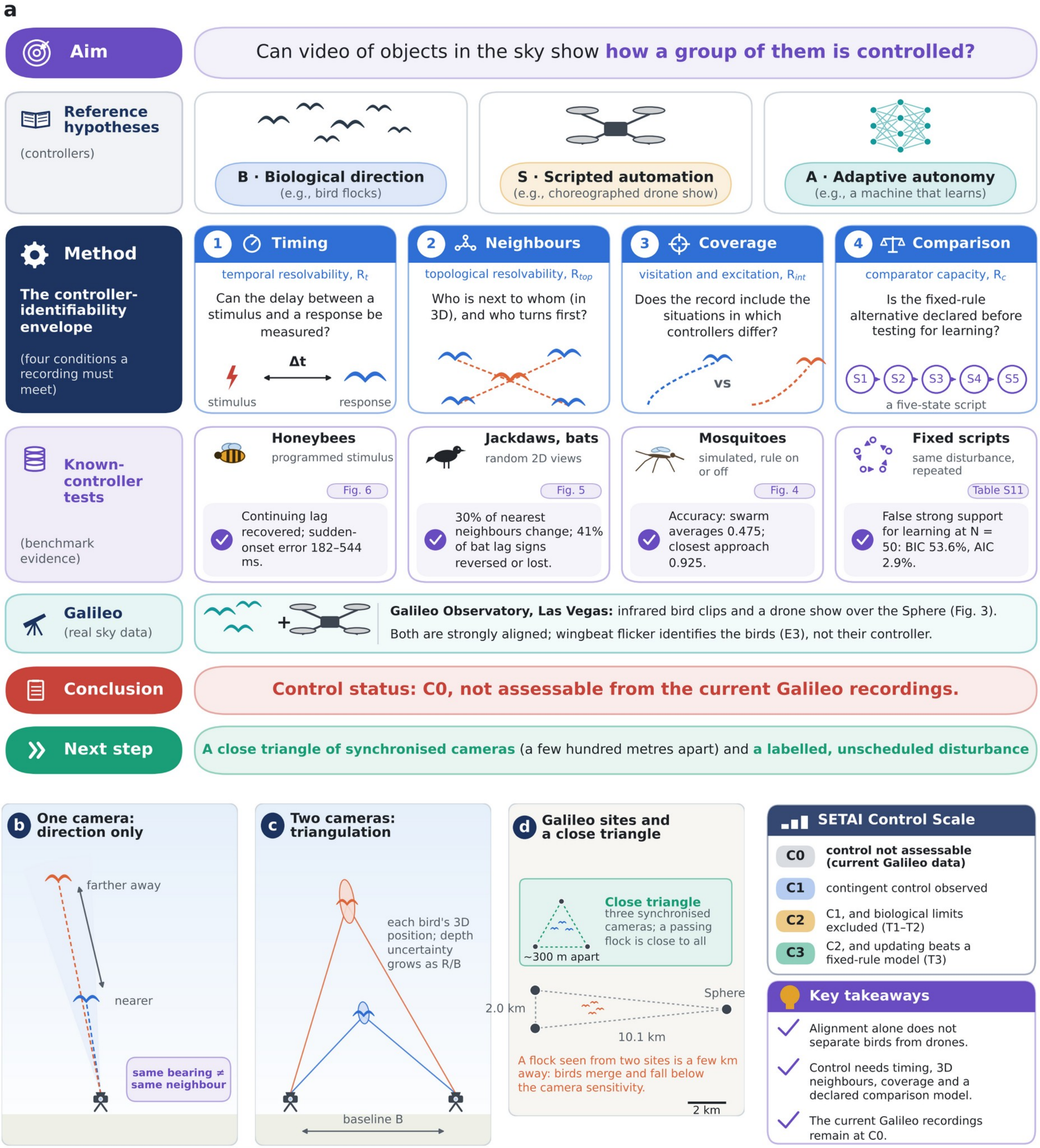

**Figure 1.** Overview of the study. (a) The aim, the three reference hypotheses for the controller (B, S, A), the four conditions a recording must meet before sky video can show how a group is controlled, the known-controller tests used to check each condition and their main results (purple), the Galileo Observatory recordings of birds and of a choreographed drone show, the resulting control status (C0) and the next step. (b) A single camera measures only the direction to each bird, so two birds on nearly the same line of sight can be far apart in depth. (c) Two cameras a baseline B apart triangulate each bird; the depth uncertainty (ellipses) grows roughly as R/B, where R is the distance to the birds. (d) The three Galileo sites near Las Vegas, drawn to scale, are 2.0 and 10.1 km apart, so a flock seen from two sites is a few kilometres away, where neighbouring birds merge and fall below the camera sensitivity; a close triangle of cameras a few hundred metres apart (inset, not to the scale of the map) would bring passing flocks within a few hundred metres of every camera. The boxes on the right summarise the levels of the SETAI Control Scale (Table 1) and the key takeaways. Panels b and c are schematic.

## 2. Why control cannot be read from motion alone

This section explains why the motion of a group, however well measured, cannot by itself reveal its controller, and defines the four conditions introduced in Section 1. Let a record contain the trajectories of $n$ group members over a finite interval $[0, T]$, observed with error through an observation map $h(x)$, which describes the camera geometry and its noise, together with any measured external input $u(t)$. Three properties need to be kept apart. Embodiment is what the members are, biological or technological. The execution regime is how they are controlled: by replaying a schedule, as in a drone light show; by fixed feedback on the current state, as when a bird or a drone moves away from a neighbour that comes too close; or by changing the rules with experience, as in learning. The coordination topology is how information flows: through a centre, between neighbours or through a hierarchy. These properties combine freely. A drone swarm can run decentralised fixed feedback without learning, and a bird flock can follow stereotyped local rules. We therefore treat B, S and A as reference hypotheses and do not equate shape, synchrony or decentralisation with a controller class. Two controllers are observationally equivalent on a record if either could have produced it, within measurement error, from the same recorded inputs.

> **Proposition 1 (finite-record equivalence).** For any finite motion record produced by a biological or updating controller, there is a fixed script that reproduces the observed samples exactly: a lookup table indexed by time, or by time and the recorded inputs. If the record contains no input outside the set used to build the script, no statistic computed from the record alone (polarization, correlation delays, the order of movement onsets or exchanges of position) can identify the class that produced it. For example, the drones of a light show could be programmed to replay, frame by frame, the recorded path of each bird in a flock; apart from cues of embodiment such as wingbeats, the two recordings would then be indistinguishable (Figure 2a–c).

The proof is by construction: the table stores each sampled position and replays it (Supplementary Results S4.5). It restates a known identifiability limit. A record must therefore be judged by what it can resolve, and we describe it by four coordinates, one for each condition of Section 1. (1) Timing, or temporal resolvability, $R_t = \Delta\tau/\sigma_\tau(u, \sigma_c, W)$, compares a delay $\Delta\tau$ that separates two controllers with the error $\sigma_\tau$ of its estimate. This error depends on the apparent speed of the object in the image, $u = v/(R\theta)$, where $v$ is its speed, $R$ its distance and $\theta$ the angle covered by one pixel, on the centroid noise $\sigma_c$ and on the window length $W$. (2) Neighbour structure, or topological resolvability, $R_{top}$, is the fraction of neighbours and of directional-lag signs that survive the camera view and the errors of localisation; for a stereo pair with baseline $B$, the error along the line of sight grows relative to the transverse error approximately as $R/B$. (3) Coverage, $R_{int} = (V_{rule}, E_{ext})$, separates two ways in which a record can contain the states in which the candidate rules differ: members may enter them on their own (visitation) or be driven into them by an external input (excitation). $V_{rule}$ is the observed fraction of eligible samples in a declared rule-discriminating region $\Omega_{rule}$; $E_{ext}$ is the probability of entering $\Omega_{rule}$ within a predeclared response window after a labelled external input of a specified class. $E_{ext}$ can be estimated only when such inputs, windows and eligible trials are recorded, and without them it is unknown rather than zero. Spontaneous encounters establish visitation but not external excitation or a causal effect. (4) The comparison model, or comparator capacity, $R_c$, declares a fixed-rule family and a state bound $k_{max}$, together with held-out perturbation tests. The coordinates form a profile and are not averaged. None of the present datasets tests T3 with unscheduled external excitation of discriminating states and withheld perturbation types.

Corollary 1 (discriminating excitation is required for the proposed T3 test). Routine closed-loop motion may not distinguish candidate controllers, which is why system identification requires excitation that is informative for the model family and estimand (Ljung, 1999; Forssell & Ljung, 1999). For T3 this means a labelled, unscheduled input that reaches $\Omega_{rule}$, a specified response window and adequate measurement resolution, for example an obstacle or a predator introduced without warning, after which the response of each member can be measured (Figure 2d). Visiting $\Omega_{rule}$ is necessary for observing a local rule, but it does not show that an external input caused the visit. A programmed formation change therefore cannot leave C0 merely because its onset propagates across a group.

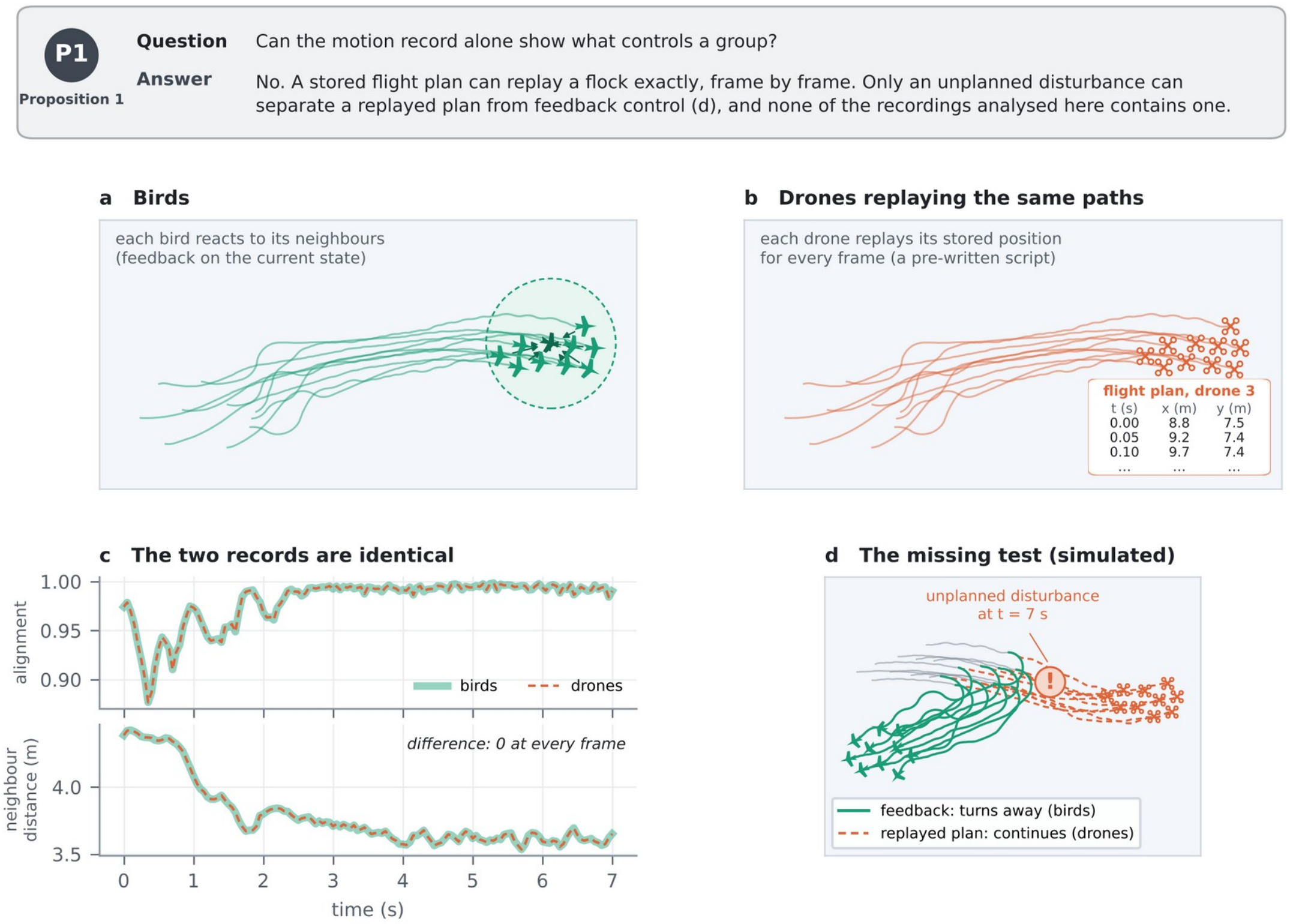

**Figure 2.** Identical motion, different controllers: a simulated illustration of Proposition 1 and Corollary 1. (a) Ten simulated birds follow fixed local rules: each turns away from a neighbour closer than 3.6 m, aligns with neighbours within 11 m (dashed circle, around the darker bird) and is drawn weakly toward the group. (b) Ten drones fly a stored flight plan that gives, for every frame, the position recorded for one bird in (a); part of the plan of one drone is shown. (c) Alignment (polarization) and mean nearest-neighbour distance computed from the two records coincide at every frame, as does every other statistic of the record. (d) The test required by Corollary 1, which none of the recordings analysed here contains: an unplanned disturbance appears at 7 s on the common path (grey, before 7 s). The feedback rules of the birds turn them away from it, whereas the replayed plan continues unchanged. Similar motion therefore does not show that two groups are controlled in the same way. The disturbance separates replay from feedback, not birds from drones as such: drones running feedback, such as collision avoidance, would also turn away, and telling them from birds needs other evidence, such as wingbeat flicker or motion beyond biological limits. Cues of embodiment, such as wingbeats, are deliberately left out. As in Figures 3–7, the banner states the question and the main finding; the badge refers to Proposition 1.

Corollary 2 (parsimony is not a controller label). A sufficiently rich fixed script can reproduce any finite response sequence (Moore, 1956). A declared state bound makes model comparison testable, but the winning model is still not a mechanism. In our benchmark, a k-state script has $k + 1$ fitted parameters including the noise variance, and an exponential response curve has four. For $k = 5$, $\Delta BIC = N \ln(RSS_{fixed}/RSS_{curve}) + 2 \ln N$, so the growing penalty can favour the compact curve even when a fixed script generated the data (Schwarz, 1978). A criterion that rewards compact models can thus make a fixed script look like a controller that learns. We call this parsimony effect an adaptation mirage only when the preference for the curve is read as evidence of learning. Section 5.5 and Supplementary Methods S5 test its sensitivity to the criterion with AIC (Akaike, 1974), exact Bayesian leave-one-out prediction and marginal likelihoods. The five-state example is not an exact proof of observational equivalence, because its saturating mean differs from a continuing exponential, unlike the unrestricted replay of Proposition 1. Its first four states also remain singletons as $N$ grows, so the usual large-sample argument for a common $\ln N$ penalty per parameter does not apply uniformly.

**Corollary 3 (transfer is necessary, and so is evidence of updating from error).** Because a script indexed by the number of disruptions can produce the adaptation mirage, a test on a withheld type of perturbation is needed to rule out replay tables and count-indexed schedules: a drone swarm tested against one kind of obstacle, for example, should then meet a kind it has not met before. A robust fixed-feedback controller, however, can also handle new perturbations without changing its policy. Duran, Eldadi and Loeb (2026) accept either history-dependent change or transfer to new conditions as evidence against scripted automation. For C3 we propose a stricter rule that requires both transfer to withheld perturbation types and a rule or parameter that changes with past performance error beyond the declared fixed-feedback family.

**Corollary 4 (the observation map is part of the claim).** Observational equivalence holds within measurement error. A single camera measures the direction to each member but not its distance. When it projects 3D motion onto 2D ($B \to 0$, $\sigma_{\parallel}/\sigma_{\perp} \to \infty$), members that look adjacent may be far apart in depth, so interaction partners and leader–follower lags can change from one plausible view to another, and $R_{top}$ falls. Timing depends on what is estimated. Cross-correlating a sustained, known waveform of duration $W$ uses $M = fW$ samples and averages down centroid noise, whereas detecting the onset of an abrupt perturbation from short causal derivatives leaves a timing error that scales as $\sigma_c/u$. Localisation (E2), which for a flock means triangulation from at least two cameras, therefore sets the range and baseline limits of both $R_{top}$ and $R_t$.

These statements connect established results. Observational equivalence and identification are basic ideas in econometrics (Rothenberg, 1971), interventions separate causal graphs that observation alone cannot (Pearl, 2009), and a lookup table can pass any finite behavioural test without sharing the mechanism behind the behaviour (Block, 1981). Trajectory studies infer interaction parameters within a model family chosen in advance (Lukeman et al., 2010; Katz et al., 2011; Herbert-Read et al., 2011), and robots placed inside animal groups (Halloy et al., 2007) or flown at a flock as predators (Sankey et al., 2021) supply interventions in the sense of Corollary 1. SETAI is harder because the observer chooses neither the controller family nor the intervention. The analyses below ask which claims survive when the local mechanism, the external input or the 3D structure is known, that is, on data for which the right answer is known in advance.

## 3. Data

We use two kinds of data. Galileo Observatory recordings of birds and of a drone show are the application, and public datasets in which the controller is known test the four conditions one at a time.

Table 2 lists each dataset with its independent unit of analysis, the coordinate it tests and its main limitation. Frames, random views and Monte Carlo noise draws are repeated observations within a unit, so inference is made at the level of the simulation, trial, flock, pair, flight or recording window. Because species, task, sensor geometry and sampling rate differ between archives, the datasets are used to set limits along the four coordinates and are not pooled into one classifier.

The bird recordings are the five Galileo Observatory clips used by Haqq-Misra et al. (2026), archived on Zenodo with the published track of each object (Haqq-Misra, 2026). The clips are 8-bit HEVC encodings of FLIR Boson 640 output (640 × 512 px, 60 frames $s^{-1}$) from cameras 1 and 5 at the Galileo Project site near Las Vegas, Nevada, and contain 1,705, 1,071, 1,123, 554 and 857 frames (flyer1–flyer5). Three were recorded in September 2026, in the late afternoon (flyer1) and around sunset (flyer2, and flyer3 with the Sun 2.7° below the horizon), and two shortly after sunrise in February 2026 (flyer4, flyer5; Table S9). Solar elevations were computed for Las Vegas (36.17° N, 115.14° W) and are approximate for the site. The published tracks give frame, x and y for 123–925 frames per clip.

The drone recordings show a choreographed light show over the Las Vegas Sphere, filmed by cameras 3 and 4 of the Dalek unit at the Sphere on 15 September 2025 between 09:15 and 09:45 UTC (02:15–02:45 local time) in four 15 min files (54,000 frames each, same format). Hundreds of drones rose from the horizon at about 09:20:47 UTC, formed a sequence of figures with a short pause near 09:25:30 and disappeared at about 09:30:40 UTC. At this range each drone is unresolved (1–2 px) and appears as a point source.

To test coverage, we use two deposited variants of a mosquito agent-based model in which a short-range collision-avoidance rule is switched off or on (Cribellier et al., 2026): 20 independent 120 s simulations of 10 agents per condition, sampled at 50 Hz, with a 6 mm trigger when avoidance is on. Encounters arise from the agents' own motion, so these data test visitation of rule-relevant states, not external excitation. Four outdoor runs of 30 autonomous drones (Vásárhelyi et al., 2018, 2019), one per condition, illustrate reorganisation under fixed feedback. Their obstacle layouts were planned and their rules tuned offline, so they offer neither unscheduled perturbations nor a test of online learning.

To test timing ($R_t$), we use freely flying honeybees that followed a programmed visual stimulus; the data contain the stimulus trajectory and the simultaneously reconstructed X position of each bee (Islam & Faruque, 2022). The deposited files do not state the sampling rate; the source study gives 50–120 frames $s^{-1}$ in its Methods and 60–120 Hz in its abstract. We assume 120 Hz, report lags in samples and convert them to milliseconds at that rate (at 50 Hz they would be 2.4 times longer). The source study estimated transport delays of 5–110 ms from fitted transfer functions. Our cross-correlation lag is the apparent input–output tracking lag, and we use it only to test whether a known sustained relationship survives Galileo-like observation noise.

To test neighbour structure ($R_{top}$), we use 3D trajectories of six wild jackdaw flocks (Ling et al., 2019) and 30 paired bat flights supplied at 180 Hz after spline fitting (Roy et al., 2019). The jackdaws test whether polarization and nearest-neighbour identity survive 256 random 2D projections, and the bat pairs whether the sign of an operational turning lag does. The chimney-swift A segment (Evangelista et al., 2017a, 2017b; 15,296 frames at 29.97 Hz, 510 frames sampled at about 1 Hz) is used for the 3D-error and camera-range calculations (Section 4.6).

**Table 2.** Data sources, observational units, roles in SETAI calibration and principal limits.

| Dataset | Independent unit | Role in the identifiability envelope | Primary limit |
| --- | --- | --- | --- |
| Galileo Observatory LWIR clips of birds | 5 clips; 11 tracks; one 1.08 s trio | E3 confounder verification; biological-origin baseline | Single view; no labelled disruption; C0 |
| Galileo recording of the Sphere drone show | 6 × 60 s windows from two cameras | Choreographed contextual comparison for synchrony and onset waves | Flight script unavailable; unresolved sources; planned transitions; C0 |
| Pigeon–RobotFalcon | 43 flights (35 ≥ 5 s) in four disjoint small flocks plus one reused large flock | Supplementary ecological context, not a coordinate-validation test | 5 Hz (200 ms); closest approach is not attack onset |
| Mosquito agent-based model & outdoor autonomous drones | 20 ABM simulations per rule state; 4 outdoor field runs of 30 drones | Visitation of the collision-rule region; planned-obstacle fixed-feedback context | Two ABM variants; 1 outdoor drone run per condition without online learning |
| Honeybee programmed stimulus | 12 accepted unique trials from 50 columns | Temporal resolvability ($R_t$) positive control for sustained tracking | Conditional selection; sampling rate not stated in the deposit; apparent lag is not neural transport delay |
| Jackdaw 3D flocks | 6 flocks; 32 sampled frames each (256 views) | Topological resolvability ($R_{top}$) for polarization versus nearest neighbours | Orthographic geometry; no occlusion or pixel model |
| Bat 3D pairs | 30 pairs; 9 with primary-guard 3D direction (256 views) | Topological resolvability ($R_{top}$) for directional turning-lag sign | 3D lag is a reference correlation, not causal leadership |
| Chimney-swift 3D | 510 sampled frames from one segment | Stereo 3D-error tolerance ($\sigma_\perp/d_{NN}$) and Galileo camera-range limits | One roosting segment; automated tracks |
| Synthetic replay, abrupt onset and power | 180 benchmark tracks; 2,000 injections and 4,000 power records per condition | Finite-record equivalence, abrupt-onset $R_t$ floor, $R_c$ power and adaptation mirage | Declared model families; one latency per disruption |

# 4. Methods

## *4.1 Galileo images of birds and drones*

In the Galileo bird clips, detections were linked into tracks, and oscillations of brightness (flux) and of the thresholded silhouette were compared with matched patches of sky to test for the wingbeat of flapping flight. In the drone show, group polarization (the alignment of headings, from 0 to 1) and the order in which drones started to move were treated as descriptive quantities. Supplementary Methods S3 gives the detection, photometry and show-analysis protocols, Supplementary Results S4 the detailed results and Supplementary Methods S1 the synthetic replay benchmark. The supplementary pigeon analysis uses flights, not frames, as the sampling unit and keeps the four small flocks separate from the reused large flock (Supplementary Methods and Results S2).

All analyses used Python 3 with NumPy, SciPy, pandas, h5py, Matplotlib and OpenCV; scripts, processed tables, source SHA-256 hashes, software versions and validation outputs are provided in the reproducibility archive.

## *4.2 Detecting a known collision-avoidance rule (coverage)*

This analysis asks whether a local rule known to be present can be detected from trajectories, and which measurements detect it. In the mosquito model (Cribellier et al., 2026), positions were smoothed with a quadratic 11-sample Savitzky–Golay filter and differentiated twice by central differences. For each focal agent, acceleration was projected onto the unit vector pointing to its nearest neighbour, so that negative values mean acceleration away; values below $10^{-9}$ m s$^{-2}$ in magnitude (straight flight) were set to zero so that their sign did not depend on floating-point rounding. Swarm-level (macro) summaries were computed at 10 Hz and close-encounter features at the native 50 Hz, and both were summarised within each simulation (20 per condition). The macro set comprised median polarization, RMS swarm radius, mean speed and median nearest-neighbour distance. The pre-specified close-encounter set used a 14 mm analysis window that includes the 6 mm trigger distance (at least 48 focal observations per simulation; condition medians 113–114) and contained the frequency of encounters below 14 mm, the mean and lower quartile of acceleration toward the neighbour, the difference from the 14–30 mm band and the fraction of samples accelerating away. A standardised nearest-centroid classifier was evaluated by leave-one-replicate-out cross-validation, with scaling fitted inside each fold. Because we chose the window, an independent implementation repeated the analysis for windows of 10–30 mm (below 10 mm some simulations with avoidance had almost no encounters), with two further acceleration estimates (a direct Savitzky–Golay second derivative and the central difference of the model's stored velocity) and with the mean acceleration toward the neighbour as the only feature. We also recorded the closest approach, the smallest nearest-neighbour distance in each simulation. The four outdoor drone GPX runs (Vásárhelyi et al., 2018, 2019) were trimmed by 30 s at shared boundaries, steps faster than 20 m $s^{-1}$ were removed (2,637 jump edges among 664,029 points) and tracks were interpolated to a 5 Hz grid across gaps of up to 0.6 s while the drones were more than 3 m above ground. Horizontal polarization and turning episodes ($> 20°\ s^{-1}$ over three steps with $\Phi > 0.7$) were summarised within each run.

### *4.3 Neighbour structure in a single camera view*

This test asks what a single camera view keeps of a flock whose three-dimensional structure is known. For each jackdaw flock, 32 frames with at least three birds were selected evenly across the record. We drew 256 viewing axes uniformly on the sphere with a fixed seed and used the same axes for every flock. Positions and velocities were projected onto the plane perpendicular to each axis, and projected velocities were renormalised before 2D polarization and nearest neighbours were computed. Values were averaged within view and flock; the six flocks, not the 192 frames or 1,536 flock–view combinations, are the replicates. The 305 isolated pairs in the archive were excluded, because nearest-neighbour identity cannot change when $n = 2$.

For each bat, positions were differentiated, velocity was normalised to a unit heading and the heading was differentiated to give a turning vector. The directional lag was the lag that maximised the demeaned vector correlation between the partners' turning vectors within ±150 ms. A sign was kept only when the peak lay outside a ±1-frame dead band and inside the search window, the correlation was at least 0.15 and the peak exceeded the best peak of opposite sign by at least 0.02. The same estimator was applied to 256 random projections, with more permissive and more conservative thresholds as sensitivity analyses. The 3D lag serves as a reference for observation sensitivity rather than as causal ground truth.

### *4.4 Timing of responses and the comparison model*

This test asks whether the delay between a known stimulus and the response to it can still be measured after Galileo camera noise is added. Honeybee windows of 4 s (480 samples), stepped every 1 s, were screened, and at most one window per unique trial was kept in which the best correlation at a positive lag was at least 0.75, exceeded the best negative-lag correlation by 0.01 and lay within 0–24 samples (0–200 ms at 120 Hz). Three exact duplicate input–output pairs among the 50 columns were excluded, and twelve unique trials met the rule. Each accepted pair was decimated by two (60 Hz at the assumed rate) and scaled to RMS apparent output speeds of 5–200 px $s^{-1}$. The programmed input was left exact, and the bee output received randomly oriented residual position noise from the Galileo drone pool (0.048 px per axis; 583 clean segments of hovering drones) or the bird pool (0.19 px; five published bird tracks). In 200 noise realisations per trial, noise class and speed, a lag was detected when the peak correlation was at least 0.5 at a lag of 0–11 frames and recovered when the detected peak lay within one frame of the clean 60 Hz lag. Because the noise is defined per frame, this test does not depend on the assumed sampling rate. Three checks used an independent implementation: an estimator without smoothing (z-scored, detrended signals; windows stepped every 0.5 s); the selection repeated with 3, 4 and 6 s windows and minimum correlations of 0.65–0.85 (100 realisations per setting); and a negative control in which each accepted bee window was paired with a stimulus segment it had not followed, from the same trial at least 2 s away or from another trial, at 25 px $s^{-1}$ (200 realisations).

This sustained-input test was paired with an abrupt-onset injection–recovery test (Supplementary Figure S2a, Supplementary Table S5). Two straight synthetic tracks moving at 5–200 px $s^{-1}$ received independent Galileo residuals from the drone or bird pool; one member was deflected by 50° over 0.2 s and the other turned by 30° (or 10°) over 0.3 s, 100 ms later. Onsets were recovered with a strictly causal 11-frame endpoint derivative and thresholds set to the larger of fixed values (5° and 10%) and four robust standard deviations of the pre-event noise (2,000 injections per condition).

The comparator test asks how often a fixed script that receives the same disturbance repeatedly is mistaken for a controller that learns. Comparator capacity was tested with one latency per event, $y_i = \tau_i + e_i$, in disruption-count simulations (4,000 records per condition) and in a paired criterion-sensitivity test with 4,000 five-state-script records at each of $N = 20$, 30 and 50, independent unit Gaussian errors and $\tau_i = 2 \exp[-\min(i - 1, 4)/3]$. The same records were compared by BIC, AIC, an exact Bayes factor and the exact Bayesian leave-one-out (LOO) log predictive density. AIC and BIC use maximum-likelihood fits; the Bayesian comparisons use proper priors and integrate over the exponential time constant. Ordinary LOO is undefined for the script’s first four singleton states, so we report Bayesian LOO with its prior sensitivity rather than an arbitrary substitute prediction. Supplementary Methods S5 and Table S11 give the model definitions, thresholds, checks and results.

### *4.5 Statistical inference*

Frames within a record are serially dependent, so uncertainty was estimated with resampling schemes that respect the design. (i) For the line test, which asks whether the flicker spectrum of a bird contains a stronger line than the surrounding sky, an empirical null came from sky apertures that followed each published bird's path on the same frames at offsets of 15–105 px (15 px grid), discarding offsets that left the usable field, entered the timestamp or passed within 12 px of another detection in more than 5% of frames (45–134 apertures per clip, 455 in total). A bird's empirical p-value is the fraction of its clip's apertures, counting the bird itself, that reached its line ratio; the 99th percentile of apertures with at least 300 frames gives a 1% false-alarm level for the 600-frame drone records. (ii) For drone-show onsets, onset times were permuted among the participating drones and the first mover was re-selected in each of 20,000 permutations, because taking the earliest onset as the origin biases $\rho$ upward. (iii) For pigeons, condition labels were permuted within configurations (200,000 relabellings for the mean of the four small-flock contrasts; all 15 for the large flock), and 95% intervals came from resampling flights within configuration and condition (20,000 resamples). (iv) For chimney swifts, 95% intervals of medians came from a moving-block bootstrap of frames with 60 s blocks, longer than the decorrelation time of the series (5,000 resamples).

For the reference datasets, resampling followed the independent unit. Mosquito accuracy and AUC were compared with 3,000 permutations of replicate labels (2,000 in the sensitivity analyses), and distance–response curves use 3,000 replicate bootstraps. Jackdaw results were summarised within flock and reported across the six flocks, bat intervals came from 20,000 bootstrap resamples of the 3D-resolved pairs, and honeybee Monte Carlo results were summarised within trial and bootstrapped across the 12 accepted trials (3,000 resamples). These intervals describe repeatability under the stated filters.

### *4.6 Why three-dimensional positions are needed, and at what distance*

Neighbour relations and leader–follower order can be measured only when each member is located in three dimensions, which requires triangulating the same bird from at least two cameras (Corollary 4). This section asks how precise the positions must be and up to what distance from the cameras the Galileo instruments could deliver them. To find how precise 3D localisation must be before neighbour relations can be used, we added Gaussian errors to the 3D positions of all swifts in each of the 510 sampled frames and recomputed each bird's nearest neighbour and its seven nearest neighbours (starlings interact with about six to seven topological neighbours; Ballerini et al., 2008). The per-axis error $\sigma$ was set as a fraction (0–1) of the frame's median nearest-neighbour distance $d_{NN}$, either equal on all axes or three times larger along the vertical axis, which is close to the line of sight of an upward-looking camera, with five repetitions per level and frame. We report the median across frames of the fraction of true neighbours recovered, the $\sigma$ at which the nearest-neighbour fraction falls to 0.8 with a moving-block bootstrap interval (60-frame blocks, 2,000 resamples) and, as a deterministic baseline, nearest-neighbour agreement after orthographic projection onto the xy, xz and yz planes. These results and those of Section 4.4 were converted into maximum camera ranges using the angular pixel size $\theta$ of the Galileo cameras (a 50° horizontal field across 640 px, 1.36 mrad per pixel on average; Loeb et al., 2026). We considered three requirements. Members must be at least 2 px apart ($R \leq d_{NN}/(2\theta)$). The 3D error must be small enough to keep 80% of nearest neighbours, taking the per-axis error as the transverse error of the farther camera, $\sigma \approx R\theta\sigma_c$, with centroid noise $\sigma_c$ of 0.048 px, as measured for the hovering drones, or 0.19 px, as measured for the birds. Finally, the apparent speed must be high enough for latency errors of tens of milliseconds (Section 5.4), $R \leq v/(\theta u_{min})$, with $u_{min} = 50$ px $s^{-1}$ at the drone noise level and 200 px $s^{-1}$ at the bird noise level. Because the depth error of a camera pair is larger, $\sigma_{\parallel} \approx (R^2/B)\theta\sigma_c = (R/B)\sigma_{\perp}$, these are optimistic range limits; they also ignore calibration errors between cameras and the matching of the same bird in both views.

## 5. Results

### *5.1 Birds and drones in the Galileo recordings*

We first asked what the Galileo recordings show about the objects and their control. The five published Galileo tracks were reproduced, and linked brightness and silhouette oscillations at 3.37–10.03 Hz showed the wingbeat of flying birds (Supplementary Results S4; Figures S4–S7; Table S9). Three birds flying together for 1.08 s were almost perfectly aligned (polarization 0.999) but met no disturbance. These observations show what the objects are and how they moved, but not how their motion was controlled, and the drone show illustrates why alignment and the order of movement onsets cannot reveal the controller either (Figure 3).

The show filled the lower part of both fields with up to about 550 drones per frame (Figure 3a, b). In the six windows, a median of 204–287 drones per frame were tracked for at least 5 s, and 301–487 tracks per window lasted at least 10 s.

**Synchrony.** While the drones climbed to the next figure, the median polarization of moving drones was 0.985–0.994 in the four ascent windows. During figure changes it fell to 0.82 (interquartile range 0.69–0.89), because each drone flew toward its own position in the next formation (Figure 3c). The choreographed show thus came close to the alignment of the bird trio during ascent and fell below it during transitions, so high alignment does not distinguish birds (B), scripted drones (S) and adaptive machines (A).

**Who moves first. When a flock reacts to a disturbance, the first bird to turn is followed by its neighbours, so movement spreads outward from it. We asked whether the drones showed such a wave.** Seven transitions met the criteria (Table 3). In four figure changes, 41–61 drones began moving within an interquartile range of 196–217 ms across formations 378–549 px wide, with no outward spatial order (Spearman $\rho = -0.26$ to $0.02$; one-sided permutation $p \geq 0.62$; Figure 3d). During ascent, two camera-3 transitions were spatially ordered ($\rho = 0.88$ and $0.83$; $p < 0.001$ and $p = 0.002$) and spread over 340–868 ms (10–90% range); the camera-4 view of the first of these (16 drones over 91 px) was not. Because the first mover is by definition the earliest onset, $\rho$ is biased upward even for random order (median of the permutation null 0.05–0.21); the test accounts for this. One figure change showed a weak inverse order ($\rho = -0.26$, two-sided $p = 0.025$) that does not survive correction for seven transitions. The observed onset patterns are compatible with pre-written choreography; verifying the exact script requires the operator’s flight and execution logs.

**Brightness flicker. A flapping bird changes its infrared brightness at its wingbeat frequency, so we compared this flicker in birds and in hovering drones.** Forty-nine drones met the hovering and isolation criteria, all in camera 4. Their modulation depth between 2.5 and 29 Hz was 2–10% of the mean flux (median 5%), against 6–27% for the five birds measured the same way. In the line test (Figure 3e), four birds showed strong lines at their wingbeat frequencies, 23–72 times the local continuum, each exceeding every sky aperture in its clip (empirical $p = 0.007$–$0.022$); the fifth, flyer4, reached 8.1 ($p = 0.43$), although its wing cycle is visible in the silhouette series (Figure S6). The hovering drones had a median ratio of 8.2 (interquartile range 7.0–10.8; maximum 21.3). Thirteen of them exceeded the heuristic reference $\ln(N/0.01)$, three at exactly 12 Hz (the HEVC key-frame rate), seven above 17 Hz and three between 3 and 10 Hz, but so did 20% of sky apertures with at least 300 frames. The empirical 1% false-alarm level for such records, 18.4, was exceeded by four birds and one drone; it was calibrated on the daytime and twilight sky of the bird clips and is approximate for the night-time Sphere recordings. Flicker strength separates most birds from most hovering drones, but the two distributions overlap when sources are unresolved (1–2 px).

**Perturbation search and control status.** No drone exceeded the pre-specified criterion of local velocity deviation ($> 6$ px $s^{-1}$ from the median of its six nearest neighbours for $\geq 1$ s) in any window, although this does not prove that small drifts or tracking dropouts were absent. Under the definitions of the framework (Table 1), neither the five bird clips nor the six windows of the drone show can be assessed for control. Both are single-camera records without distance information, so the localisation criterion of the evidence gate is not met (E2 $< 3$), and neither shows a contingent response to a labelled external input: the trio met no external event, and the show contains planned choreography without an available flight script or an externally labelled disruption. Both records therefore stay at C0 (control not assessable), and the missing evidence is range-resolved tracks and an unplanned perturbation. Table 4 places the Galileo records on the four coordinates of the envelope.

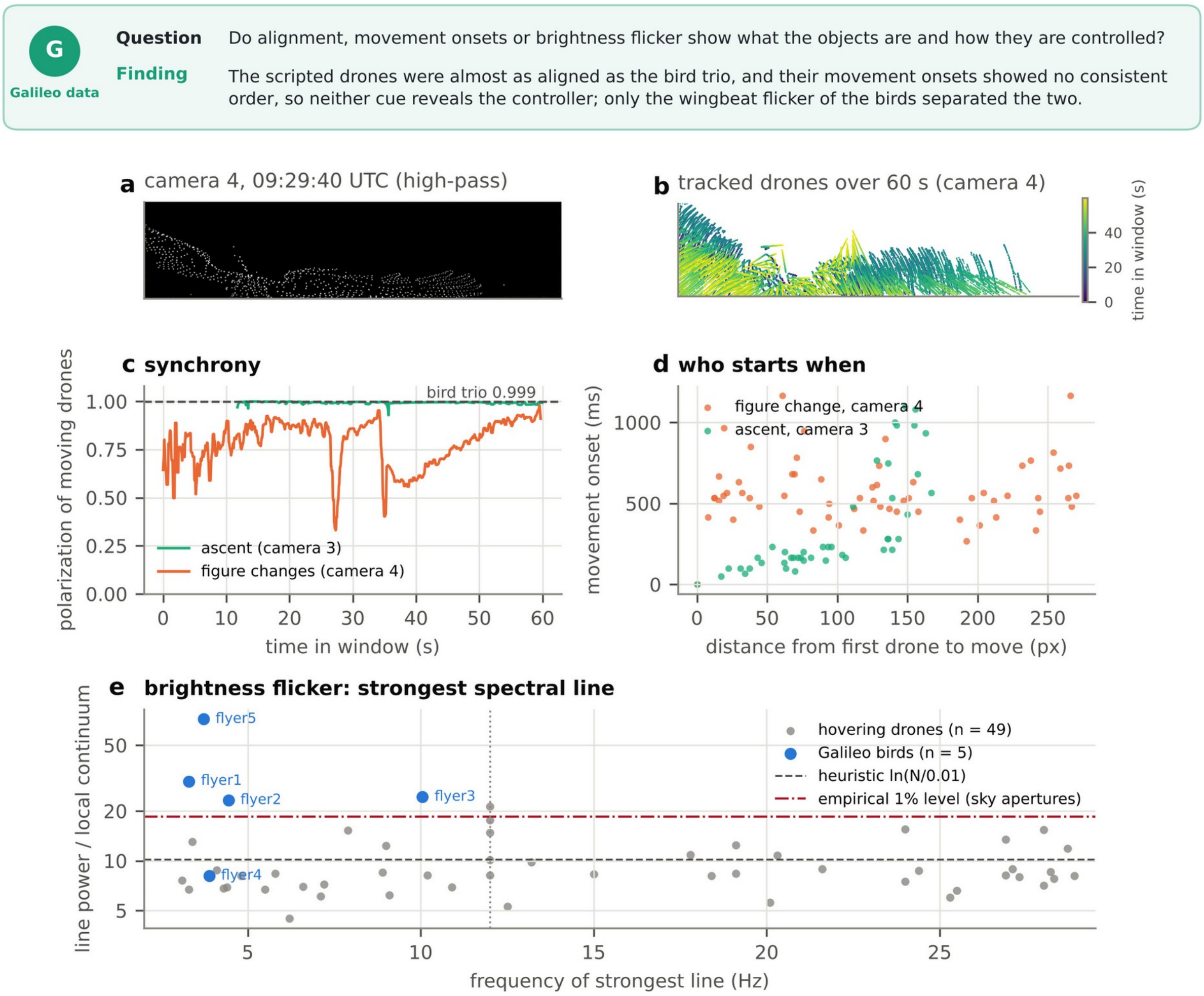

**Figure 3.** The drone show over the Las Vegas Sphere. As in Figures 4–7, the banner states the question and the main finding, and the badge gives the condition of Figure 1 that the figure tests (G, Galileo data). (a) A high-pass-filtered frame of camera 4 (lower part of the field) during a figure. (b) Positions of the drones tracked during one 60 s window, coloured by time. (c) Polarization of the moving drones during an ascent (camera 3) and during figure changes (camera 4), smoothed over 0.5 s; dashed line, the bird trio. (d) Movement onset against distance from the first drone to move, for a figure change and for an ascent. (e) Strongest spectral line between 2.5 and 29 Hz, relative to the local continuum, for the 49 hovering drones and the five birds; dashed line, heuristic independent-bin reference $\ln(N/0.01)$; dash-dotted line, empirical 1% false-alarm level from sky apertures in the bird clips (records of at least 300 frames); dotted line, 12 Hz codec key-frame rate.

**Table 3.** Movement-onset transitions in the drone show.

| Camera | Onset (UTC) | Phase | Drones | Onset IQR (ms) | 10–90% range (ms) | Extent (px) | $\rho$, onset vs distance | p, outward order |
| --- | --- | --- | --- | --- | --- | --- | --- | --- |
| 3 | 09:21:17 | ascent | 44 | 346 | 868 | 247 | 0.88 | <0.001 |
| 4 | 09:21:17 | ascent | 16 | 142 | 192 | 91 | −0.18 | 0.95 |
| 4 | 09:24:09 | figure change | 41 | 217 | 350 | 549 | −0.26 | 0.99 |
| 4 | 09:24:17 | figure change | 61 | 200 | 417 | 440 | −0.06 | 0.82 |
| 3 | 09:26:37 | ascent | 13 | 283 | 340 | 81 | 0.83 | 0.002 |
| 4 | 09:29:29 | figure change | 50 | 196 | 460 | 547 | −0.13 | 0.92 |
| 4 | 09:29:37 | figure change | 54 | 200 | 395 | 378 | 0.02 | 0.62 |

Transitions with at least 10 drones and at least 1 s from the window edges. Phase is taken from the window: ascent windows had median polarization $\geq 0.985$, figure-change windows 0.82. IQR, interquartile range of onset times; extent, largest distance between participating drones; $\rho$, Spearman correlation between onset time and distance from the first drone to move. The two transitions at 09:21:17 are the same event seen by the two cameras. p, one-sided permutation test for outward order with the first mover re-selected in each of 20,000 permutations (Section 4.5).

## ***5.2 Coverage: a known rule appears only in close encounters***

We next asked whether a local rule known to be present can be detected from motion. In the simulated mosquito swarms, swarm-level summaries did not recover whether collision avoidance was on: leave-one-replicate-out accuracy was 0.475 and AUC 0.440 (permutation $p = 0.670$ for accuracy; Figure 4c). Polarization, swarm radius and median spacing did not differ between the variants on their own (Mann–Whitney $p \geq 0.51$), speed is the same in every simulation, and adding speed variability and turning rate gave 0.575 ($p = 0.28$; turning rate alone, $p = 0.053$). Adding the pre-specified close-encounter features ($< 14$ mm) raised accuracy to 0.675 and AUC to 0.718 ($p = 0.039$ for accuracy, two-sided $p = 0.091$ for AUC), and the close-encounter features alone gave accuracy 0.650 and AUC 0.748 ($p = 0.066$ and 0.087). These permutation tests compare each classifier with chance, not feature sets with each other, and apply only to the two simulated variants.

The local rule left a signature in close encounters around the 6 mm trigger. Below 14 mm, the median over simulations of the mean acceleration toward the nearest neighbour was $+0.118$ m $s^{-2}$ with avoidance off and $-0.063$ m $s^{-2}$ with avoidance on, although single simulations overlapped (Figure 4b). The contrast held across the tested windows (Figure 4d, Supplementary Table S7). The 14 mm window is an analysis choice, not the physical activation threshold, and centred smoothing spreads a brief acceleration signature across neighbouring samples, so these estimates do not locate the rule onset or establish a causal latency. For windows of 10–30 mm and the two other acceleration estimates, the mean acceleration toward the neighbour alone classified the rule with accuracy 0.725–0.900 (AUC 0.858–0.985; permutation $p \leq 0.001$ in every case). Its median was positive with avoidance off for every window and negative with avoidance on for every window up to 26 mm. The pre-specified analysis was the least favourable of these: the same five features computed from the direct second derivative gave 0.800 at 14 mm instead of 0.675. How often agents came close did not differ between the variants ($p$ = 0.22–1.0). Closest approach gave the clearest signature. With avoidance off, agents came within 2.3–6.1 mm of each other (median 3.2 mm) and 19 of 20 simulations went below the 6 mm trigger distance; with avoidance on, the closest approach was 3.9–9.1 mm (median 6.7 mm) and only one simulation went below 6 mm. Closest approach alone classified the rule with accuracy 0.925 (AUC 0.975, $p < 0.001$). The rule shows up in rare encounters a few millimetres apart, but not in how often agents meet or in global order. The outdoor drone runs (739.6–877.2 s of usable 5 Hz data per run) show the reverse situation, a large change in global order without learning. Median horizontal polarization was 0.979 [IQR 0.941, 0.985], 0.976 [0.967, 0.983] and 0.974 [0.964, 0.983] in the unobstructed 4, 6 and 8 m $s^{-1}$ runs, but 0.772 [0.609, 0.896], with 15 high-turn episodes, in the 6 m $s^{-1}$ obstacle run, where fixed local rules tuned offline reorganised the swarm. Together, the two cases show that a summary of global order can miss a rule that is present (mosquitoes) and can change strongly without any learning (drones).

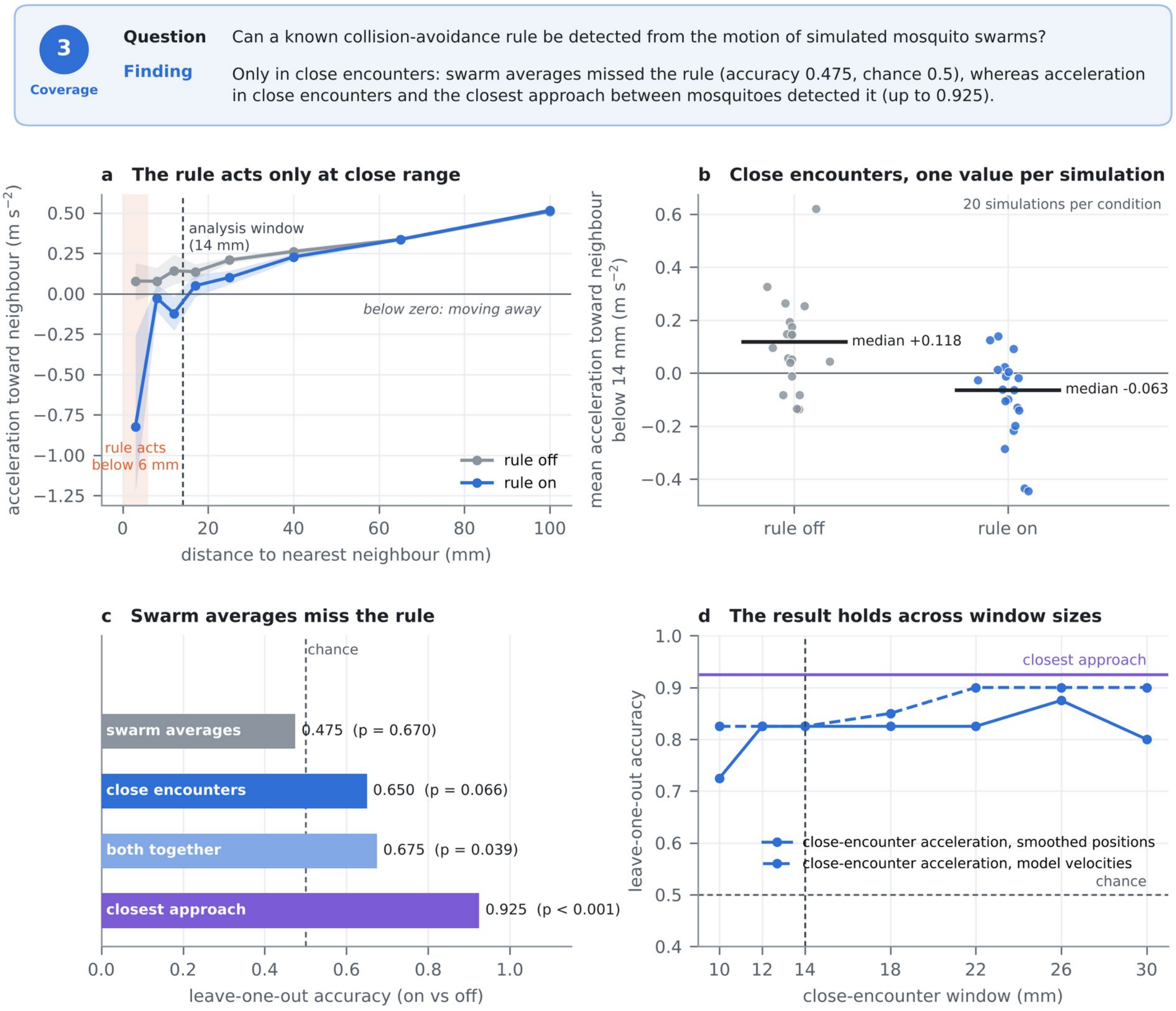

**Figure 4.** A known collision-avoidance rule in a mosquito agent-based model. (a) Mean acceleration toward the nearest neighbour against separation with collision avoidance off or on; negative values mean acceleration away, shading gives replicate-bootstrap 95% intervals, the shaded band marks distances below the 6 mm trigger distance and the dashed line the 14 mm analysis window. (b) Mean acceleration toward the neighbour below 14 mm, one value per simulation; horizontal bars are medians. (c) Leave-one-replicate-out accuracy of the pre-specified feature sets (swarm-level summaries, close-encounter features alone, both together) and of the closest approach, with label-permutation p values; the dashed line marks chance. (d) Accuracy of the mean acceleration toward the neighbour alone for close-encounter windows of 10–30 mm, computed from smoothed positions and from the model's stored velocities; the purple line gives the accuracy of the closest approach reached in each simulation. Twenty independent simulations per condition.

### *5.3 Neighbour structure: what a single camera view loses*

We then asked what a single camera view keeps of flocks whose three-dimensional structure is known. Across the six jackdaw flocks, the median of the flock medians of nearest-neighbour retention across random views was 0.700 (range 0.620–0.821; Figure 5a), and in a median of 90.6% of views fewer than 80% of nearest neighbours were kept. The median absolute polarization error was only 0.0079 (range 0.0062–0.0282; Figure 5b), with mean 3D polarization of 0.920–0.988. A single view can thus keep the alignment of a flock almost exactly while changing who appears to be next to whom, which is the information needed to infer an interaction rule. In the frame shown in Figure 5d, e, for example, a typical view gives 8 of 24 birds a wrong nearest neighbour while polarization changes only from 0.991 to 0.997.

The primary thresholds gave a 3D lag direction for 9 of the 30 bat pairs; the other 21 were unresolved even in 3D. Across these nine pairs, a 2D view reproduced the 3D direction in a mean of 0.591 of views (pair-bootstrap 95% interval 0.493–0.706), reversed it in 0.152 (0.055–0.263) and left it unresolved in 0.257 (0.138–0.377; Figure 5c). Permissive, primary and conservative thresholds kept 14, 9 and 7 directional pairs, with agreement of 0.531, 0.591 and 0.577. A single view therefore does not fix which bat leads; that requires three-dimensional positions.

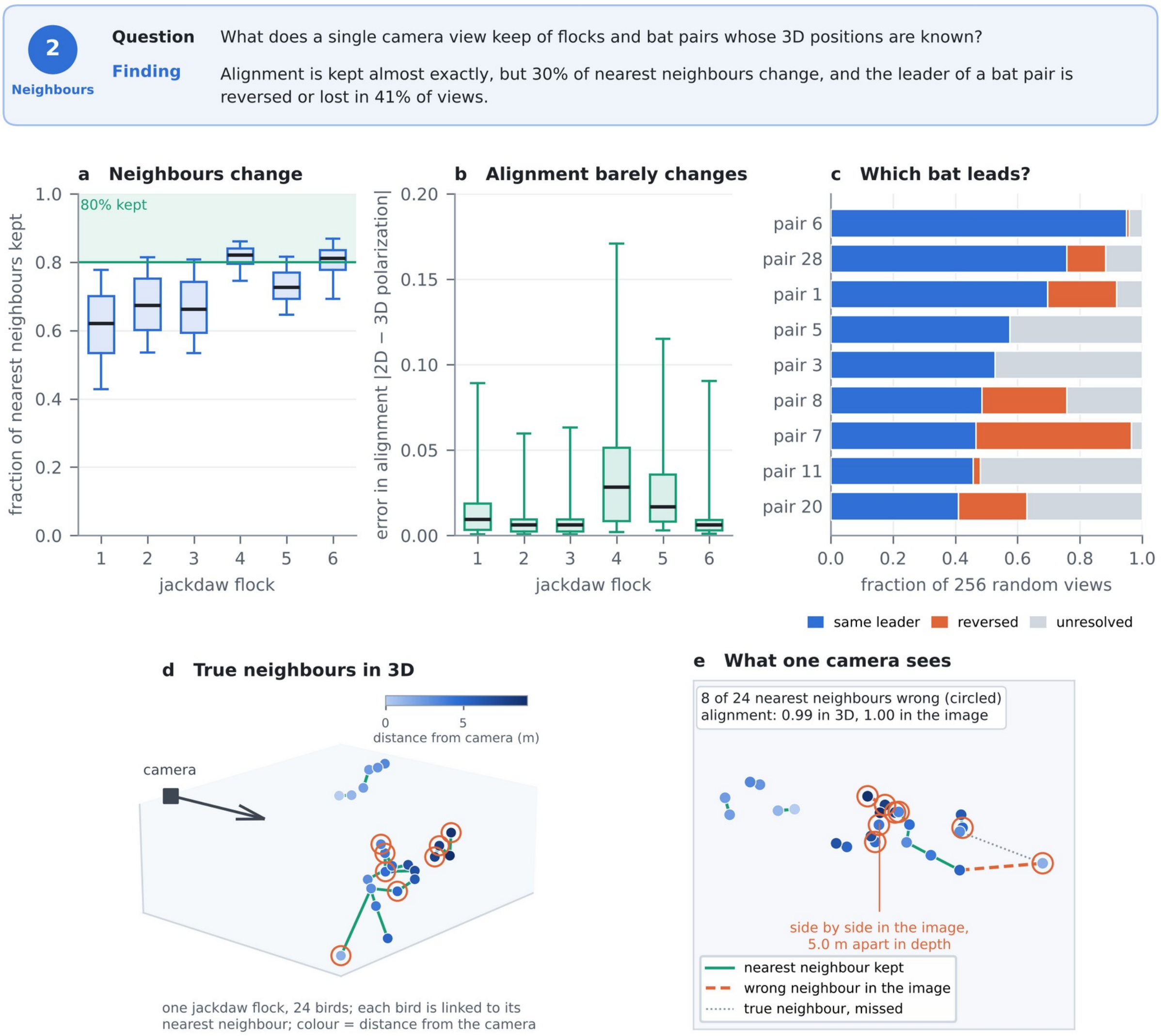

**Figure 5.** What a single 2D view keeps and loses. (a) Nearest-neighbour retention after projecting six jackdaw flocks onto planes perpendicular to 256 uniformly random axes; each box summarises the views after averaging 32 sampled frames within a flock, and the green line and shading mark retention of at least 80%. (b) Absolute difference between projected and 3D polarization for the same frames and views. Boxes show quartiles and whiskers the 5th–95th percentiles. (c) Fraction of the 256 views that gave the same turning-lag order as the 3D reference, the opposite order or no resolved order, for the nine bat pairs resolved in 3D under the primary thresholds. Flocks and pairs are the units of inference. (d) One frame of jackdaw flock 3 (24 birds) in 3D, with each bird linked to its nearest neighbour; colour gives the distance from a camera whose line of sight is close to horizontal. (e) The same frame as that camera sees it, in a view whose retention (0.67) is close to the median across flocks (0.70). Eight of the 24 birds (circled) are given a wrong nearest neighbour (dashed lines; dotted line, a true neighbour that is missed), and two birds that appear side by side are 5.0 m apart in depth, yet polarization is 0.991 in 3D and 0.997 in the image. Data from Ling et al. (2019).

### *5.4 Timing: what can be measured in Galileo noise*

We next asked whether the delay between a known stimulus and a response survives the noise of Galileo video. After three exact duplicate columns were removed, 12 unique honeybee trials contained a 4 s window that met the positive-lag rule. Their clean apparent input–output lag had a median of 13.5 samples (range 2–23), or 112.5 ms (16.7–191.7 ms) at the assumed 120 Hz (Figure 6a, b). This lag includes the phase of the bee's closed-loop dynamics and is not the 5–110 ms transport delay of the source study's model. The test is conditional, because trials without a clear lag were not included. The estimator without smoothing accepted the same 12 trials and one more and gave the same lag in 9 of the 12. Apart from the strictest setting, which left a single trial, other window lengths and correlation thresholds accepted 4–24 trials with median lags of 13.5–19 samples (Supplementary Table S8).

For this sustained waveform ($M = 240$ samples at 60 Hz), the lag was recovered within one frame in most noisy realisations: at 5 px $s^{-1}$ in 0.969 of them with drone noise and 0.856 with bird noise, at 25 px $s^{-1}$ in 0.992 and 0.975, and at 100 px $s^{-1}$ in 1.000 and 0.989 (Figure 6c). Under every alternative selection with at least four trials, recovery with bird noise stayed at 0.853–0.978 at 5 px $s^{-1}$. When a bee window was paired with a stimulus segment it had not followed, the detection rule never fired (0 of 200 realisations in every trial), whereas the true stimulus was always detected. Timing the onset of an abrupt deflection was much harder at low apparent speeds (Supplementary Figure S2a, Supplementary Table S5): the onset error SD was 202 ms with drone noise at 10 px $s^{-1}$ (89% recovered) and 182–544 ms with bird noise at 10–50 px $s^{-1}$ (16–69% recovered), and fixed thresholds fired early on pre-event noise in at least 93% of these injections. The Galileo birds moved at 16–145 px $s^{-1}$ (median 70 px $s^{-1}$) and the Sphere drones at 2–11 px $s^{-1}$. Galileo video can therefore time the response to a known, continuing stimulus, but at these speeds it cannot time the start of a sudden turn to within tens of milliseconds.

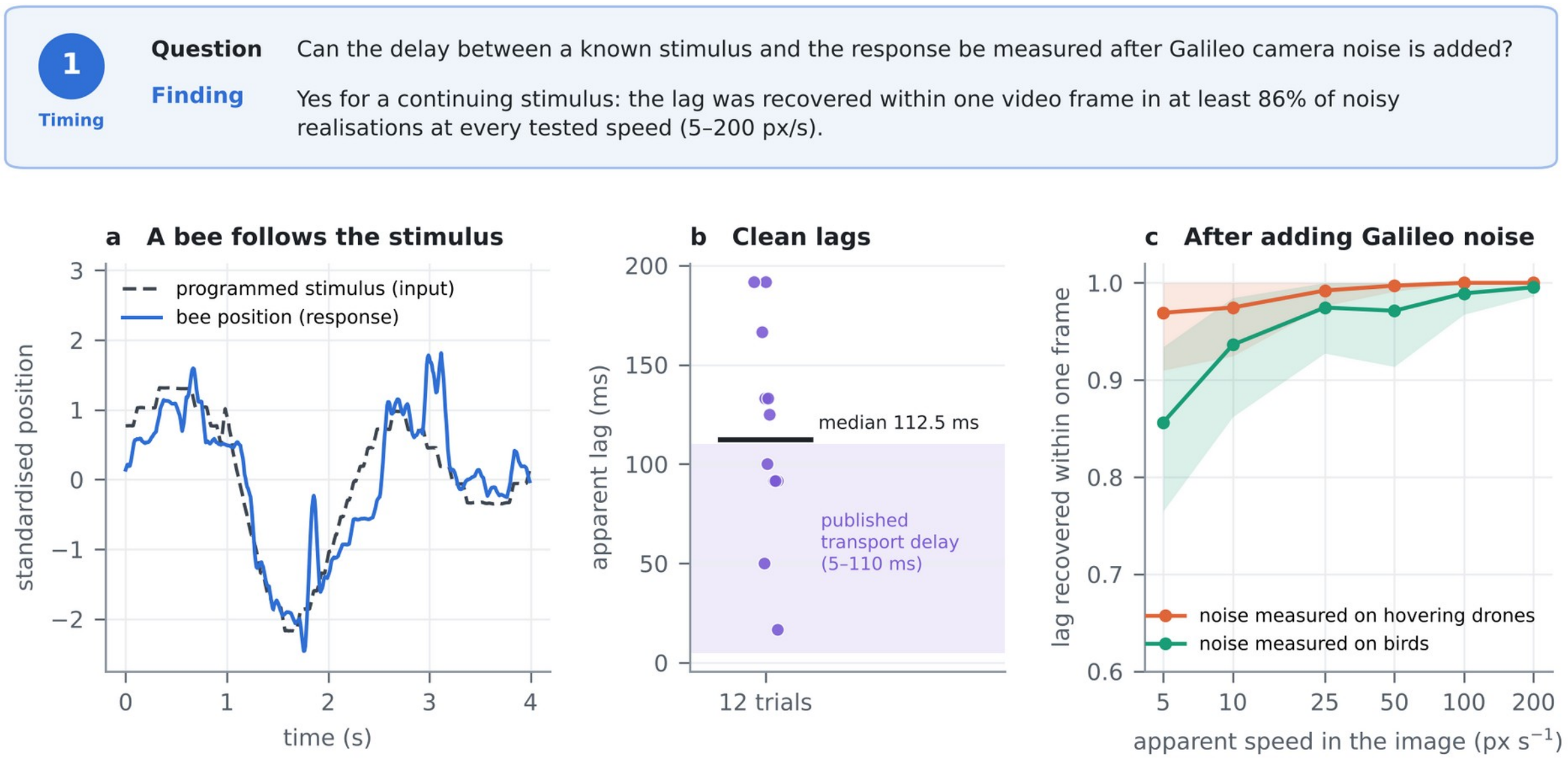

**Figure 6.** Timing a known, sustained stimulus–response relation in honeybees. (a) A representative 4 s programmed visual-stimulus trajectory and the bee's X response after standardisation. (b) Apparent lags for the 12 accepted unique trials, converted to milliseconds at the assumed 120 Hz (the deposited data do not state the rate); black line, median; shading, the 5–110 ms transport-delay range of the source transfer-function analysis, shown for context only. (c) Fraction of noisy realisations whose lag was recovered within one 60 Hz frame after scaling the output speed and adding Galileo noise measured on hovering drones or on birds. Points are means across trials; shading gives trial-bootstrap 95% intervals. Only trials with a clear positive-lag window were selected, so the panel measures conditional recoverability.

### ***5.5 Comparison model: a fixed script can look like learning***

We then asked whether repeated, identical disturbances can show that a controller learns, using responses generated by fixed scripts, which by construction do not learn. Fixed scripts were compared with a learning curve by BIC, which rewards a good fit but penalises extra parameters more strongly as the number of disruptions $N$ grows; for the five-state script we also used AIC, which penalises parameters less, a Bayes factor and Bayesian leave-one-out (LOO) prediction. Comparator capacity limited what repeated disruptions could establish. The three-state comparison reached 80% power at $\Delta BIC > 6$ for $N = 25$ at $\Delta = 4\sigma$ and for $N = 12$ at $\Delta = 8\sigma$, where $\Delta$ is the initial excess latency and $\sigma$ the latency noise; these are conditional model-comparison results, not validated C3 thresholds (Supplementary Table S6). When a five-state script generated the data, every criterion favoured the response curve in most records if only the sign of the score difference was considered. At $N = 50$, the lower AIC chose the curve in 80.1% of records and Bayesian LOO in 91.5–99.2% across the three prior scales (Supplementary Table S11). Strong preference, by contrast, depended on the criterion. A score difference above six occurred in 10.1%, 27.7% and 53.6% of records at $N = 20$, 30 and 50 under BIC, but in only 2.8–2.9% under AIC. At $N = 50$, $BF_{curve,fixed} > 20$ occurred in 13.2% of records for the reporting prior scale $s = 3$ (2.9% and 90.8% for $s = 1$ and 10), and the LOO advantage exceeded twice its pointwise standard error in 3.4% ($s = 3$); with four singleton states, these standard errors are descriptive rather than calibrated controller tests. The predictive criteria thus share the weak preference for the curve, while the growth of strong preference with $N$ comes from the $\ln N$ penalty of BIC. No criterion or threshold establishes a learning mechanism. Instead of a universal information-criterion cutoff, T3 should evaluate prediction on withheld perturbation types, declare the fixed-feedback family and require evidence of error-driven updating.

### ***5.6 Camera distance and the need for triangulation***

Finally, we asked how precisely birds must be located in three dimensions to keep their neighbour relations, and at what distance from the cameras this is possible. Errors in 3D position removed neighbours quickly (Figure 7a). With equal errors on all axes, the median fraction of swifts that kept their true nearest neighbour fell to 0.8 at $\sigma = 0.115\ d_{NN}$ (95% interval 0.113–0.117) and to 0.5 at $\sigma = 0.34\ d_{NN}$. With a line-of-sight error three times larger (as for a camera pair at about three baselines), it reached 0.8 already at $\sigma = 0.064\ d_{NN}$. The set of seven nearest neighbours was more robust: 80% of it survived up to $\sigma = 0.27\ d_{NN}$. A single horizontal view (xy) kept as many nearest neighbours as 3D tracking with $\sigma = 0.54\ d_{NN}$, and the side views were as poor as 3D errors of about one neighbour distance (xz, $0.93\ d_{NN}$) or more (yz). Keeping 80% of nearest neighbours therefore requires a per-axis error below about 0.45 m for the swifts (median $d_{NN}$ 3.89 m) and about 0.14 m for the pigeon-scale reference spacing ($d_{NN}$ about 1.25 m; Supplementary Methods S2).

Converted to camera range, the three requirements give very different limits (Figure 7b). For pigeon-like flocks ($d_{NN}$ 1.25 m, about 18 m $s^{-1}$), members stay 2 px apart up to 458 m. The 3D error stays below $0.115\ d_{NN}$ up to 2.2 km with the centroid noise of the drones, but only up to 555 m with the noisier centroids of the birds. Timing is the tightest constraint: the apparent speed needed for latency errors of tens of milliseconds is reached only within 264 m at the drone noise level and 66 m at the bird noise level. For the slower and more widely spaced swifts (3.89 m, 5.9 m $s^{-1}$), the limits are 1.4 km for separation, 6.8 and 1.7 km for precision and 87 and 22 m for timing. The three Galileo sites triangulate aircraft at kilometre ranges with a median relative distance error of 1.4% (Loeb et al., 2026), but their absolute errors include pointing and calibration contributions. Common-mode errors may partly cancel in separations measured within a frame, although this has not been shown for a reconstructed flock, so the ranges above remain optimistic centroid-noise limits. Triangulation requires the same flock to be seen from at least two sites (Figure 1d). The closest pair of sites is 2.0 km apart, so a flock seen from both is at least 1.0 km from one of them and in practice a few kilometres away, while the Sphere site is 10.1 km from the other two; a closer flock is seen by one site only. At these distances, birds spaced like the pigeons fall within a single pixel of each other, and response latencies carry errors of 100 ms or more. The birds also become faint: a pigeon with a wingspan of about 0.65 m subtends about 0.2 mrad at 3 km, a sixth of a pixel, so its infrared signal is diluted over the pixel and, at a few kilometres, falls below the sensitivity of the cameras. The separation, transverse-error and apparent-speed limits in Figure 7b scale inversely with angular pixel size, so a 5° field would extend them about tenfold if centroid noise in pixels stayed the same. At a fixed baseline B, however, depth error scales as $R^2\theta\sigma_c/B$, and a depth-limited range improves only with the square root of that factor (about 3.2-fold for a tenfold smaller $\theta$). A closely spaced triangle of cameras a few hundred metres apart would allow a flock passing over it to be triangulated from a few hundred metres, inside the separation and 3D-error limits for pigeon-like flocks (458 and 555 m), although abrupt responses of birds would still be hard to time.

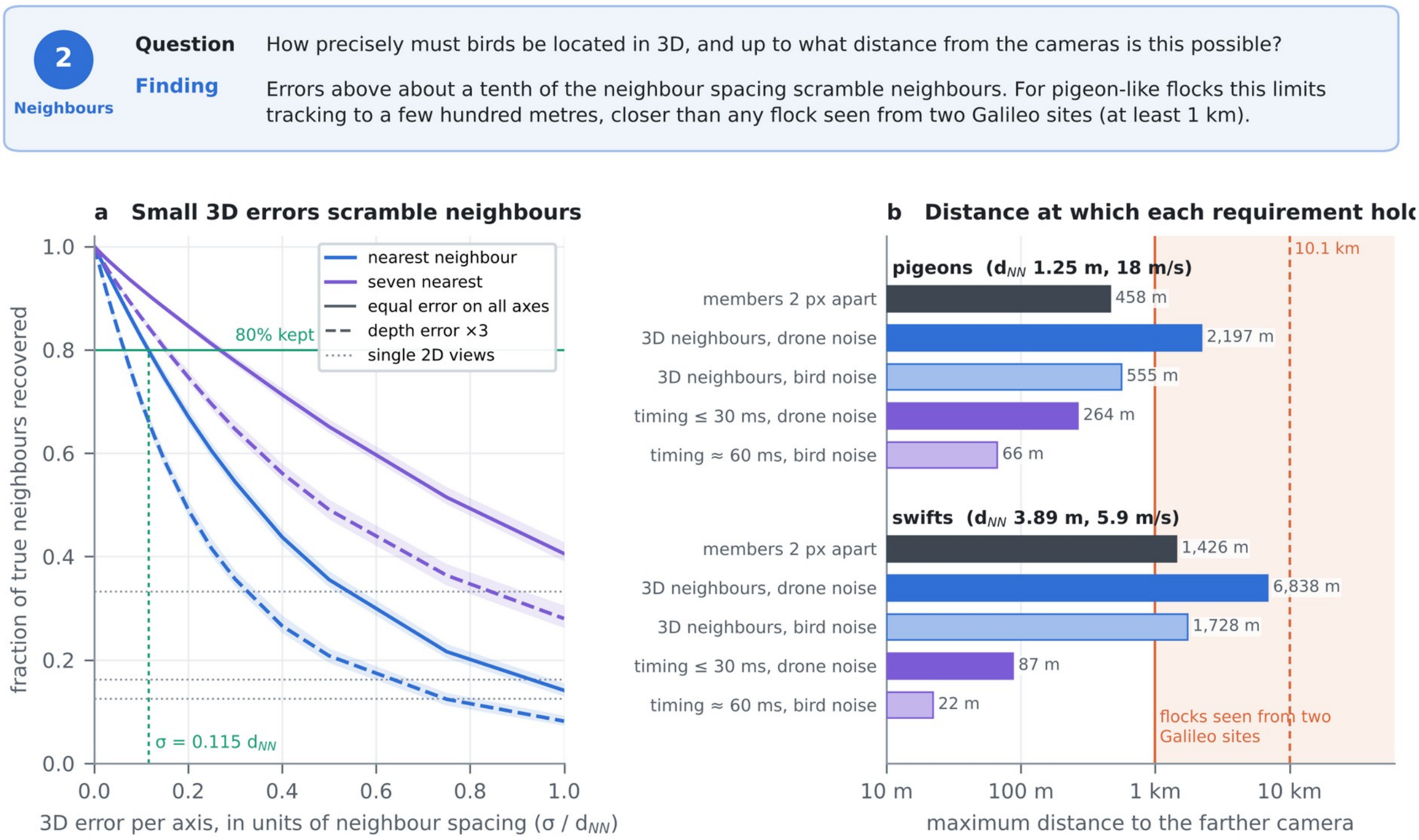

**Figure 7.** What 3D tracking of a flock would require. (a) Fraction of true neighbours recovered when Gaussian errors are added to the 3D chimney-swift positions, against the per-axis error $\sigma$ in units of the frame's median nearest-neighbour distance $d_{NN}$ (median across 510 frames; shading, interquartile range). Solid lines, equal error on all axes; dashed lines, vertical error three times larger. Dotted lines mark nearest-neighbour agreement in the three deterministic coordinate-plane projections of the same swift segment. (b) Optimistic range bounds to the farther camera at the Galileo pixel scale (1.36 mrad per pixel; Loeb et al., 2026): members at least 2 px apart; per-axis 3D error below 0.115 $d_{NN}$, with the centroid noise measured on hovering drones (0.048 px) or on birds (0.19 px); and apparent speeds of at least 50 px $s^{-1}$ (drone noise) or 200 px $s^{-1}$ (bird noise) for latency errors of tens of milliseconds (Section 5.4). Darker bars use the drone noise level and lighter bars the bird noise level. The solid line marks 1.0 km, the smallest possible distance from a flock to the farther site of the 2.0 km site pair (shading: distances of flocks seen from two sites), and the dashed line 10.1 km, the distance from the Sphere site to the other two.

# 6. Discussion

We tested four conditions on data with known controllers and applied them to Galileo recordings of birds and of a choreographed drone show. The recordings identify the objects but do not yet reveal how they are controlled, and the reference data show which condition fails and why. The paragraphs below take the evidence and the four conditions in turn.

At the evidence gate of the SETAI Control Scale (Duran, Eldadi, & Loeb, 2026), linked brightness and silhouette oscillations at 3.37–10.03 Hz identify the objects in the Galileo clips as birds (E3; Haqq-Misra et al., 2026; Pennycuick, 2001; Bruderer et al., 2010). Flux and silhouette area share pixels, so they complement each other rather than providing independent tests. The drone show illustrates why the silhouette matters. Hovering drones modulated less than most birds, but codec lines at 12 Hz and aliased rotor modulations overlapped the weakest bird line when sources were unresolved, so a wingbeat resolved in the silhouette is a more specific sign of a bird than the brightness of an unresolved source.

The mosquito benchmark shows that a rule can be present and still be invisible in global summaries: swarm averages missed the known collision-avoidance rule, whereas close-encounter acceleration and closest approach detected it. Because the agents entered the relevant region on their own, the benchmark measures visitation and says nothing about external excitation ($E_{ext}$); the planned outdoor obstacle run likewise shows drones reorganising under rules tuned offline rather than an unknown controller responding to an external disturbance. What is still missing experimentally is a labelled, unscheduled disturbance that brings the group into the states that separate the declared models (Figure 2d). The supplementary pigeon contrast provides ecological context but does not address this requirement.

Distance matters for control because neighbour relations depend on it. A single camera limits the neighbour structure that can be recovered ($R_{top}$). Random 2D views of jackdaw flocks (Ling et al., 2019) left polarization almost unchanged while changing 30.0% of nearest-neighbour assignments (Figure 5d, e), and they reversed or lost the turning-lag direction of bat pairs (Roy et al., 2019) in 40.9% of views. In stereo triangulation, depth error grows as $\sigma_{\parallel} \approx (R/B)\sigma_{\perp}$; at about three baselines, the error that still keeps 80% of chimney-swift nearest neighbours shrinks from 0.115 to 0.064 $d_{NN}$ (Figure 7a). In these highly aligned flocks, a single camera preserved global alignment much better than neighbour identity, and recovering local interaction structure from one view would need additional geometric constraints or validated model assumptions. Distance is therefore needed not to infer the size or speed of the objects, which do not reveal how a group is controlled, but to establish which members are close to each other and which one responds first.

Timing ($R_t$) depends on what is being timed. Cross-correlating a known 4 s stimulus–response waveform uses 240 frames, which is why the honeybee tracking lag (Islam & Faruque, 2022) was recovered even at 5 px $s^{-1}$ and a stimulus the bee had not followed never produced a detection. Detecting when a brief deflection starts allows no such averaging. A positive control must therefore match the quantity being estimated. Recovering a sustained lag does not validate the timing of a single event, although it shows that Galileo video can time continuous stimulus–response coupling when the input is known.

The comparison-model test separates three claims that are easily conflated: fitting a compact response curve, predicting another response to the same disruption, and identifying a controller that updates from error. The five-state script achieved the first two without the third, although the data were generated without learning. The adaptation mirage is therefore an identifiability limit of repeated identical inputs, and how often it reaches a strong-evidence threshold depends on the criterion and the threshold.

Repeated identical inputs cannot by themselves support the proposed C3 assignment. The relevant validation target is transfer to withheld perturbation types together with error-driven parameter change beyond a declared fixed-feedback family.

For the Galileo Observatory, the next observational step is a three-dimensional record of a bird flock from synchronised, calibrated cameras, with the same birds identified in each view and a 3D uncertainty for each track (Dominé et al., 2025; Loeb et al., 2026). The present layout is not suited to this (Figure 1d). Its sites are 2.0 and 10.1 km apart, so a flock seen from two of them is a few kilometres away, where neighbouring birds merge within a pixel and birds are fainter than the sensitivity of the cameras. A closely spaced triangle of cameras a few hundred metres apart, designed for this purpose, would avoid both problems. Neighbour retention in such a record should be evaluated under propagated reconstruction error and reported as an empirical $R_{top}$ profile; until then, the camera-range estimates above remain design calculations. A second step is a preregistered field experiment in the field of view of the Las Vegas array, with drones flown under declared replay, fixed-feedback and learning-enabled controllers. Operators would retain controller code and logs, label safe unscheduled disruptions and withhold perturbation types from fitting, and assessors would be blinded to controller identity. Such an experiment would calibrate the instrument on locally acquired known-answer data. Separately, the Sphere operator’s flight plan and execution logs would test the assumed choreography and could provide an exact script-based negative control; without them, the show remains a contextual negative example rather than a verified execution trace.

**Table 4.** Controller-identifiability envelope: formal coordinate, falsification challenge, empirical boundary and claim limit.

| Envelope coordinate | Operational question | Falsification or positive control | Observed boundary | Permitted claim |
| --- | --- | --- | --- | --- |
| Timing ($R_t$) | Can the response delay be measured at the apparent speed of the object ($\Delta\tau / \sigma_\tau(u, \sigma_c, W)$, $u = v/(R\theta)$)? | Honeybee 4 s sustained lag versus abrupt synthetic deflection onset | Sustained lag at 5 px $s^{-1}$: 0.969 drone-noise, 0.856 bird-noise recovery (0.853–0.978 across selection rules; 0 with a mismatched stimulus); abrupt onset at 10 px $s^{-1}$: 202 ms (89%) and 544 ms (16%) | Report estimand-specific timing error; never transfer sustained waveform recovery to abrupt event onset |
| Neighbour structure ($R_{top}$) | Do neighbours and the order of turning survive a single view and triangulation errors ($\sigma_\parallel/\sigma_\perp \approx R/B$)? | 256 random views of jackdaws and bats; 3D Gaussian noise on chimney swifts | Jackdaw $\lvert\Delta\Phi\rvert = 0.0079$ but NN retention 0.700; bat lag sign 59.1% same, 15.2% opposite, 25.7% unresolved; 80% 3D NN requires $\sigma_\perp \le 0.115\ d_{NN}$ ($0.064\ d_{NN}$ at $R \approx 3B$) | In the tested flocks, alignment was more robust than neighbour identity; local graphs and lag order need additional validated geometric constraints |
| Coverage ($R_{int} = V_{rule}, E_{ext}$) | Does the record contain the situations in which the rules differ, and were they reached after a labelled disturbance? | Mosquito rule off/on tests visitation; planned outdoor obstacles do not test unscheduled excitation | Macro accuracy 0.475 ($p = 0.670$); macro + < 14 mm acceleration 0.675 ($p = 0.039$); close acceleration alone 0.725–0.900 over 10–30 mm; closest approach 0.925; median below 14 mm +0.118 vs −0.063 m $s^{-2}$; fixed drone rules drop $\Phi$ from 0.976 to 0.772 in obstacles | Local rule recovery is supported; $E_{ext}$ and the full T3 intervention requirement remain untested |

| Envelope coordinate | Operational question | Falsification or positive control | Observed boundary | Permitted claim |
| --- | --- | --- | --- | --- |
| Comparison model ($R_c$) | Is the fixed-rule comparison model declared in advance, and is learning tested on new kinds of disturbance? | Open-loop replay, disruption-count $\Delta$BIC $> 6$ power and $k = 5$ learning-like script test | $k = 5$ script at $N = 50$: $\Delta$BIC $> 6$ in 53.6%; $\Delta$AIC $> 6$ in 2.9%; lower AIC in 80.1%; BF and LOO depend on priors and thresholds (Supplementary Table S11) | C3 requires transfer to withheld perturbations and error-driven parameter updating beyond a declared fixed-feedback family (proposed here) |
| Current Galileo profile & design gap | How far is the 2.0 km Las Vegas array ($R \geq 1.0$ km, $\theta = 1.36$ mrad $px^{-1}$) from flock identifiability? | Galileo bird clips, Sphere drone show and pigeon-scale range model ($d_{NN} = 1.25$ m, $v = 18$ m $s^{-1}$) | E3 verified; C0 status. At 1.0 km, range exceeds separation limit (458 m) by 2.2×, bird 3D NN limit (555 m) by 1.8× and onset timing limits (264 m / 66 m) by 3.8–15×; flocks seen from two sites are in practice a few km away, where birds fall below camera sensitivity | Add a closely spaced camera triangle with baselines of a few hundred metres, or narrow-field (~5°) tracking cameras; about 10× gain in plotted idealised bounds, but only about 3.2× in depth-limited range at fixed baseline |

Any controller claim (C1–C3) is limited by the weakest of the four coordinates it needs. The last row compares a pigeon-like flock ($d_{NN} = 1.25$ m, $v = 18$ m $s^{-1}$) at 1.0 km, the geometric lower bound on the range to the farther camera of the 2.0 km Galileo site pair ($\theta = 1.36$ mrad $px^{-1}$), with the limits in Figure 7b. The C3 requirement in the Comparator row is the stricter rule proposed in Corollary 3.

## 7. Conclusion

This work asked whether video of objects in the sky can show how a group of them is controlled. We stated four conditions that a recording must meet: the response delay must be measurable (timing, $R_t$); neighbours and the order of turning must survive the camera views and the errors of triangulation (neighbour structure, $R_{top}$); the record must contain the situations that separate the candidate controllers, reached through a labelled external disturbance rather than by chance (coverage, $R_{int}$); and the fixed-rule comparison model must be declared in advance and protected against under-declared scripts and the adaptation mirage (comparison model, $R_c$). Public data with known controllers tested timing, neighbour structure, visitation of rule-relevant states and the comparison model; the full T3 test of external disturbance and updating remains prospective. In the Galileo Observatory recordings, the objects in the five clips are birds (E3), and the Sphere show is choreographed drones with an unverified flight script. Both stay at C0, because each was filmed by a single camera and met no unplanned disturbance. Telling birds from drones by how they are controlled will require triangulated positions, which the present sites, kilometres apart, cannot provide for bird flocks. The practical route is a closely spaced camera triangle or narrow-field (about 5°) tracking cameras beside the wide-field all-sky arrays, calibrated on drones flown under declared controllers in their field of view.

## Declarations

**Acknowledgements.**

**Funding.** This research received no specific grant from any funding agency in the public, commercial, or not-for-profit sectors. The Galileo Project is supported by private donations to Harvard University.

**Competing interests.** The authors declare no competing interests.

**Author contributions.**

**Use of generative AI.** During the preparation of this manuscript, V.D. used Claude (Anthropic), Gemini (Google) and GPT/Codex (OpenAI) for code development, simulation auditing, literature screening and critical review and editing of drafts. All authors reviewed and verified the source data, code, numerical outputs and manuscript text and take full responsibility for the final manuscript.

**Data and code availability.** The five Galileo Project flyer clips and published tracks are archived on Zenodo (Haqq-Misra, 2026); the Las Vegas Sphere recordings are archived by the Galileo Project. Public trajectory and model data are available for pigeons (https://doi.org/10.5061/dryad.905qfttkc), outdoor autonomous drones (https://doi.org/10.5061/dryad.mq85r61), mosquitoes (https://doi.org/10.5061/dryad.69p8cz9bw), honeybees (https://doi.org/10.6084/m9.figshare.19493642.v1 and https://doi.org/10.6084/m9.figshare.19493597.v1), jackdaws (https://doi.org/10.5061/dryad.kb8js06), bats (https://doi.org/10.7294/W4639MWR) and chimney swifts (https://doi.org/10.5061/dryad.p68f8). The accompanying reproducibility archive contains the analysis scripts, processed tables, validation summaries, random seeds and figures for every analysis and falsification test, including the independent implementations used for the sensitivity analyses and negative controls in Supplementary Tables S7 and S8 and the criterion-sensitivity simulation in Supplementary Table S11.

# Supplementary material

## *Supplementary Methods S1. Synthetic benchmark*

The three reference generators produced ten-second, 60 frame $s^{-1}$ image-plane trajectories for groups of 3 and 10 members with two prescribed member deflections at 3.5 and 7.0 s. Generator B used delayed local-neighbour alignment and attraction rules (60–150 ms sensorimotor delay); generator S returned deflected members to fixed slots on a pre-written path; and generator A received the true event times, reassigned spatial slots by optimal assignment (Kuhn, 1955) and halved its programmed detection latency and re-planning interval after the first event. Because this acceleration is a hard-coded state transition triggered by an event counter rather than policy optimization from experience, it represents programmed state dependence rather than online learning.

We generated 30 independent replicates for each generator and group size (180 trajectories) using deterministic seeds. Each trajectory and measurement-noise realisation was evaluated under three estimator variants: (i) a reversed rotation sign, which mapped a 45° group heading vector to the positive y axis instead of the positive x axis, combined with a centred 11-sample quadratic Savitzky–Golay derivative; (ii) a frame aligned with the mean group heading, with the centred derivative retained; and (iii) the aligned frame with a strictly causal (past-only) 11-sample quadratic endpoint derivative. Variant (i) combines two implementation errors that are easy to make and is included to show how such choices alter T3 features. Spatial slot exchange is the fraction of members whose slot changed after optimal geometric matching; it measures geometric permutation of identical units, not functional role differentiation in the team-cognition sense (Cooke et al., 2013; Eldadi & Tenenbaum, 2025).

True event onset times and the identity of the deflected member were supplied directly to all three estimators, so blind event detection was not evaluated. A member was scored as responding when its heading deviated by more than 5° or its speed by more than 10% from the pre-event mean for at least four consecutive frames within 1.5 s. The centred 11-frame derivative uses up to five future frames (83 ms of look-ahead); the past-only endpoint derivative removes look-ahead but is noisier. Because response thresholds were held fixed across estimators, latencies and non-missing response counts are estimator-sensitivity diagnostics rather than calibrated reaction times. No classifier was trained, because a blind event detector, an equal-duration zero/one/two-perturbation ablation and held-out controller families were not part of the design.

To test Proposition 1, one generated A trajectory at each group size ($n = 3$ and $n = 10$) was stored as an open-loop lookup table indexed by time and replayed over the same 10 s interval. By construction, the state-dependent generator and the replay produce identical positions at every frame of the observed record, although they would diverge under an unseen perturbation. This example motivates a declared comparator family and withheld perturbations. An information criterion compares fitted descriptions; it cannot establish the underlying updating mechanism (Supplementary Methods S5).

**Table S1.** Flicker analysis of all eleven candidate tracks.

| Clip | Track | Role | Detections | Freeze frames | Freeze-free record (s) | Resolution (Hz) | Flicker peak (Hz) | Peak / median | Peak / sky control |
| --- | --- | --- | --- | --- | --- | --- | --- | --- | --- |
| flyer1 | T5 | published track | 1095 | 0 | 18.25 | 0.06 | 3.37 | 807.1 | 353.6 |
| flyer1 | T6 | second bird, co-visible | 970 | 0 | 16.17 | 0.07 | 2.97 | 49.4 | 6.6 |
| flyer1 | T52 | fast transit | 68 | 0 | 1.13 | 0.88 | 2.65 | 25.9 | 70.4 |
| flyer2 | T5 | published track | 343 | 0 | 5.72 | 0.21 | 4.48 | 592.8 | 2,567.4 |
| flyer3 | T1 | published track | 489 | 0 | 6.72 | 0.18 | 10.03 | 167.8 | 2,124.1 |
| flyer3 | T3 | trio | 96 | 0 | 1.60 | 1.76 | 14.12 | 6.6 | 12.3 |
| flyer3 | T4 | trio | 70 | 0 | 1.17 | 0.86 | 5.14 | 6.6 | 1.4 |
| flyer3 | T5 | trio | 89 | 0 | 1.48 | 0.67 | 16.85 | 20.5 | 104.9 |
| flyer4 | T18 | published track | 432 | 0 | 7.20 | 0.16 | 3.89 | 52.5 | 35.2 |
| flyer5 | T0 | same bird as T2, before camera freeze | 247 | 28 | 3.65 | 0.38 | 7.64 | 31.0 | 70.1 |
| flyer5 | T2 | published track | 136 | 0 | 2.27 | 0.81 | 4.05 | 41.9 | 167.4 |

Resolution: frequency spacing of the periodogram on the freeze-free record. Records shorter than about 2 s give coarse frequency resolution; values for the trio members (flyer3 T3–T5) and the flyer1 transit (T52) are indicative only.

**Table S2.** Synthetic-benchmark implementation choices and their consequences for T3.

| Item | Implementation examined | Finding | Consequence for T3 | Recommended practice |
| --- | --- | --- | --- | --- |
| Event selection | Event onset and deflected member supplied by the generator | Blind event detection not tested | Response metrics are aligned to known onsets | Report as known-onset sensitivity; test a blind detector separately |
| Generator A update | Detection latency and re-planning interval halved by rule after the first event | Faster second response is hard-coded | State dependence, not learning | Separate stateful scripts from learning with a bounded fixed-rule model |
| Velocity derivative | Centred 11-frame quadratic Savitzky–Golay filter | Uses up to five future frames (83 ms) | Latencies reflect look-ahead and noise | Use causal derivatives and recalibrate thresholds |
| Coordinate frame | Rotation sign reversed (45° heading mapped to $+y$) | Group heading misaligned with $+x$ | Formation-change and slot-exchange values shifted | Align the mean group heading with $+x$ and check invariance |
| Slot-exchange metric | Optimal geometric matching (Kuhn, 1955) | Counts permutations of spatial positions | Does not measure interdependent team roles | Report as spatial slot exchange; measure each member’s contribution to a group function |
| Finite-record replay | Open-loop lookup table of one A trajectory per group size | Replay matched generator A exactly (difference 0) | A single finite record does not identify the controller | Require a declared complexity bound and novel perturbations |

The comparison shows what an algorithm computes, not what an observational record can identify.

**Table S3.** Median feature values in paired estimator-sensitivity runs (30 replicates per generator and group size; number of non-missing values in parentheses).

| Metric | Generator | n | Reversed rotation, centred derivative | Comparison variant | Change |
| --- | --- | --- | --- | --- | --- |
| Formation change (NN units) | B | 3 | 0.430 (30) | 0.371 (30) | heading-aligned frame |
| Formation change (NN units) | B | 10 | 1.540 (30) | 1.435 (30) | heading-aligned frame |
| Spatial slot exchange (fraction) | B | 3 | 0.500 (30) | 0.000 (30) | heading-aligned frame |
| Spatial slot exchange (fraction) | B | 10 | 0.450 (30) | 0.325 (30) | heading-aligned frame |
| Threshold-crossing latency (ms) | B | 3 | 56.3 (30) | 41.7 (30) | causal derivative |
| Threshold-crossing latency (ms) | B | 10 | 79.2 (30) | 29.2 (30) | causal derivative |
| Threshold-crossing latency (ms) | S | 3 | 375.0 (3) | 177.1 (30) | causal derivative |
| Threshold-crossing latency (ms) | S | 10 | 0.0 (11) | 108.3 (30) | causal derivative |

| Metric | Generator | n | Reversed rotation, centred derivative | Comparison variant | Change |
| --- | --- | --- | --- | --- | --- |
| Threshold-crossing latency (ms) | A | 3 | 16.7 (28) | 37.5 (30) | causal derivative |
| Threshold-crossing latency (ms) | A | 10 | 25.0 (29) | 41.7 (30) | causal derivative |

NN, nearest neighbour; B, local-neighbour biological generator; S, slot-return script; A, programmed state-dependent generator. Paired variants evaluate identical trajectories and noise realizations. Latencies are threshold-crossing diagnostics with uncalibrated thresholds, not reaction times; the heading-aligned frame alone leaves latencies unchanged.

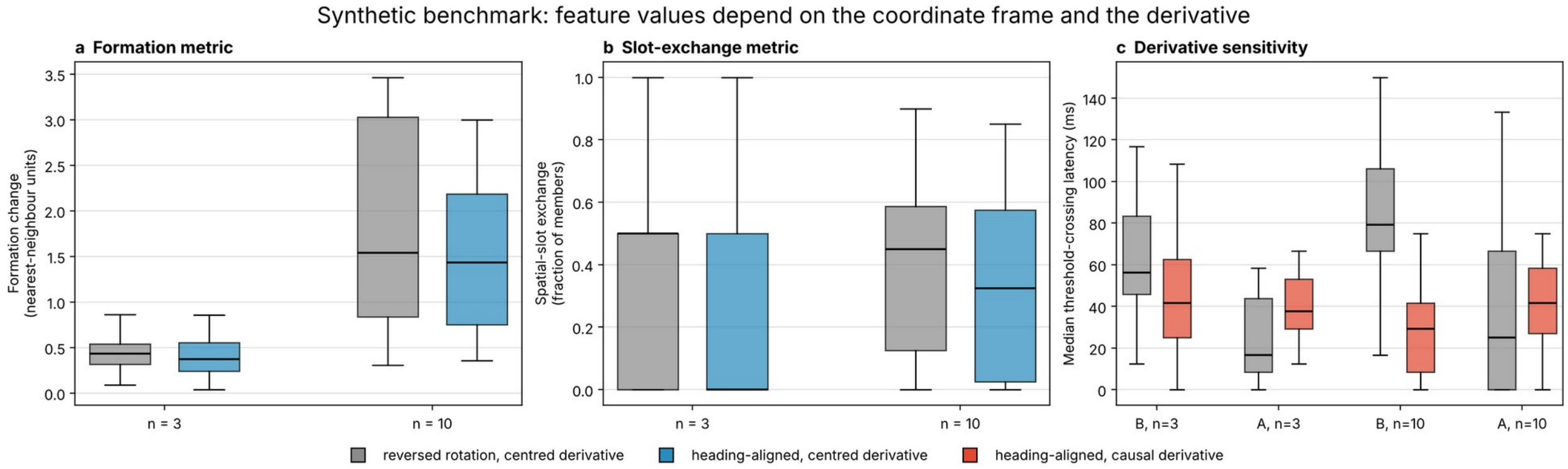

**Figure S1.** Synthetic-benchmark sensitivity. (a) Formation change and (b) spatial slot exchange in biological-generator (B) trajectories with the reversed and the heading-aligned rotation. (c) Median threshold-crossing latency under the centred derivative and the heading-aligned causal derivative for generators B and A (30 paired replicates per generator and group size; missing values omitted as listed in Table S3). Values diagnose estimator sensitivity and do not validate reaction times or controller classification.

**Table S4.** Pigeon predation-minus-control contrasts by configuration under three flight-level minimum-duration rules.

| Minimum eligible data | Configuration | Flights (control / predation) | Δ Polarization | Δ RMS radius (m) | Δ Nearest neighbour (m) | Δ Speed ($m\ s^{-1}$) |
| --- | --- | --- | --- | --- | --- | --- |
| None | 1 | 3 / 5 | −0.0496 | +11.29 | +0.18 | −4.83 |
| | 2 | 3 / 5 | −0.0140 | +0.35 | +0.26 | −4.15 |
| | 3 | 3 / 5 | −0.0004 | +0.63 | −0.07 | −4.82 |
| | 4 | 3 / 5 | −0.0028 | +0.59 | +0.18 | −0.84 |
| | 5 (large) | 4 / 6 | +0.0183 | −1.13 | −0.23 | +3.58 |
| 5 s (primary) | 1 | 3 / 3 | −0.0031 | +0.31 | +0.20 | −3.00 |
| | 2 | 3 / 4 | −0.0007 | −0.26 | +0.21 | −3.22 |
| | 3 | 3 / 5 | −0.0004 | +0.63 | −0.07 | −4.82 |
| | 4 | 3 / 5 | −0.0028 | +0.59 | +0.18 | −0.84 |
| | 5 (large) | 2 / 4 | −0.0002 | −0.36 | −0.10 | +2.07 |
| 10 s | 1 | 3 / 3 | −0.0031 | +0.31 | +0.20 | −3.00 |
| | 2 | 3 / 4 | −0.0007 | −0.26 | +0.21 | −3.22 |
| | 3 | 3 / 5 | −0.0004 | +0.63 | −0.07 | −4.82 |
| | 4 | 3 / 4 | −0.0005 | +0.16 | +0.14 | −0.84 |
| | 5 (large) | 2 / 4 | −0.0002 | −0.36 | −0.10 | +2.07 |

Contrasts are differences between condition means of flight-level medians. Configurations 1–4 are mutually disjoint small flocks; Configuration 5 is a large flock of the same 34 individuals. The 5 s rule is the primary supplementary analysis.

**Table S5.** Injection–recovery of disruption-response latencies in real Galileo noise.

| Noise | Apparent speed ($px\ s^{-1}$) | Recovered (30°) | Error SD, 30° (ms) | Robust SD, 30° (ms) | Error SD, 10° (ms) | Early triggers, fixed thresholds (30°) |
|---|---|---|---|---|---|---|
| Drone (point source) | 5 | 56% | 314 | 222 | 421 | 100% |
| | 10 | 89% | 202 | 124 | 320 | 93% |
| | 25 | 100% | 84 | 25 | 160 | 25% |
| | 50 | 100% | 28 | 25 | 61 | 2% |
| | 100 | 100% | 9 | 0 | 21 | 0% |
| | 200 | 100% | 6 | 0 | 9 | 0% |
| Bird | 5 | 6% | 600 | 593 | 537 | 100% |
| | 10 | 16% | 544 | 605 | 533 | 100% |
| | 25 | 41% | 281 | 173 | 418 | 100% |
| | 50 | 69% | 182 | 99 | 300 | 94% |
| | 100 | 89% | 118 | 49 | 189 | 58% |
| | 200 | 100% | 57 | 25 | 78 | 13% |

Abrupt-onset challenge with 2,000 injections per condition, the causal 11-frame derivative and noise-scaled thresholds (visualized in Supplementary Figure S2a). Robust SD = 1.4826 × median absolute deviation; values of 0 mean that most errors fell within one frame (16.7 ms). Early triggers are the fraction for which the fixed-threshold rule fired before the true onset. This estimand differs from the sustained-lag positive control in Figure 6.

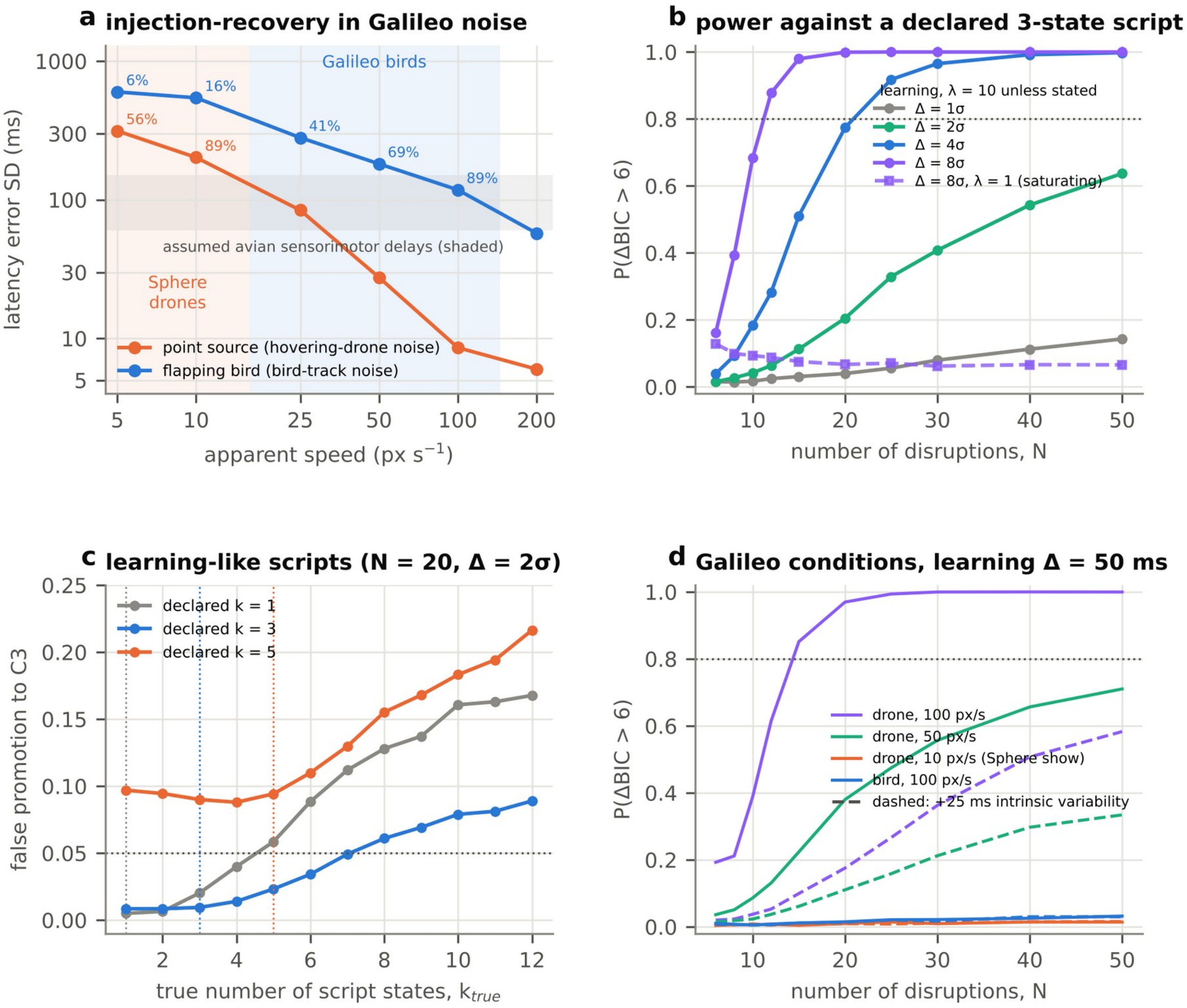

**Figure S2.** Abrupt disruption-onset timing, disruption-count power and the BIC adaptation mirage. (a) Injection–recovery of abrupt deflection-response latencies in empirical Galileo noise: standard deviation of recovered onset error against apparent speed for drones (hovering-drone noise) and birds (bird-track noise) using the causal 11-frame derivative, noise-scaled thresholds and a 30° response; labels give the fraction recovered when below 100%. Shading marks the apparent speeds of the Galileo birds and Sphere drones, and the 60–150 ms biological sensorimotor delay band. (b) Probability that $\Delta$BIC exceeds 6 against a declared three-state counter script for exponential updating ($\lambda = 10$, $\Delta = 1–8\sigma$) and saturating updating ($\lambda = 1$). (c) Fraction exceeding the BIC threshold against true script complexity $k_{true}$ ($N = 20$, $\Delta = 2\sigma$) for declared $k = 1$, 3 and 5, showing under-declaration effects ($k < k_{true}$) and the comparator-penalty effect at $k = 5$. The panel label “false promotion” denotes this criterion exceedance, not a validated C3 decision; criterion and prior sensitivity are reported in Supplementary Table S11. (d) Power under Galileo noise conditions ($\Delta = 50$ ms, $\lambda = 10$, declared $k = 3$) with and without 25 ms of intrinsic trial-to-trial variability (4,000 simulated records per point).

**Table S6. Number of disruptions required to favour an exponential response curve over a declared three-state script** (power $\geq 0.8$ at $\Delta$BIC $> 6$ with size $\leq 0.05$), and size of the test.

| $\Delta/\sigma$ | $\lambda = 1$ | $\lambda = 3$ | $\lambda = 10$ | $\lambda = 30$ |
| --- | --- | --- | --- | --- |
| 0.5 | > 50 (0.01) | > 50 (0.01) | > 50 (0.04) | > 50 (0.03) |
| 1 | > 50 (0.01) | > 50 (0.03) | > 50 (0.14) | > 50 (0.14) |
| 2 | > 50 (0.01) | > 50 (0.12) | > 50 (0.64) | > 50 (0.63) |
| 4 | > 50 (0.02) | > 50 (0.57) | 25 | 40 |
| 8 | > 50 (0.07) | 12 | 12 | 20 |

| $\Delta/\sigma$ | $\lambda = 1$ | $\lambda = 3$ | $\lambda = 10$ | $\lambda = 30$ |
| --- | --- | --- | --- | --- |
| Size, correctly declared script | | | | |
| k = 1 | N = 10: 0.014 | N = 20: 0.003 | N = 30: 0.003 | N = 50: 0.002 |
| k = 3 | N = 10: 0.013 | N = 20: 0.008 | N = 30: 0.007 | N = 50: 0.008 |
| k = 5 (learning-like) | N = 10: 0.029 | N = 20: 0.093 | N = 30: 0.277 | N = 50: 0.517 |
| k = 5 (random states) | N = 10: 0.004 | N = 20: 0.016 | N = 30: 0.038 | N = 50: 0.072 |

Entries give the required N; "> 50" gives the power reached at $N = 50$ (curves shown in Supplementary Figure S2b–d). $\Delta$, initial excess latency; $\sigma$, standard deviation of latency errors; $\lambda$, response-curve time constant in disruptions. The “size” entries are rates of exceeding $\Delta BIC > 6$ under a script with the declared number of states, not calibrated false C3 assignments; at $k = 5$ (six parameters versus four for updating), the BIC complexity penalty produces the adaptation mirage (0.517 at $N = 50$).

**Table S7.** Mosquito model: sensitivity of rule recovery to the close-encounter window and the acceleration estimate (independent implementation; 20 simulations per condition).

| Window (mm) | Median acceleration, off / on ($m\ s^{-2}$) | Encounter p | Mean acceleration only, smoothed | Mean acceleration only, model | Close-encounter set, smoothed | Close-encounter set, model |
| --- | --- | --- | --- | --- | --- | --- |
| 10 | +0.060 / −0.174 | 0.22 | 0.725 (0.868) | 0.825 (0.932) | 0.800 (0.838) | 0.750 (0.922) |
| 12 | +0.054 / −0.173 | 0.39 | 0.825 (0.858) | 0.825 (0.885) | 0.775 (0.825) | 0.775 (0.897) |
| 14 | +0.070 / −0.169 | 0.61 | 0.825 (0.875) | 0.825 (0.912) | 0.800 (0.840) | 0.775 (0.915) |
| 18 | +0.094 / −0.084 | 1.00 | 0.825 (0.880) | 0.850 (0.922) | 0.800 (0.848) | 0.875 (0.927) |
| 22 | +0.121 / −0.097 | 0.98 | 0.825 (0.938) | 0.900 (0.953) | 0.850 (0.912) | 0.925 (0.943) |
| 26 | +0.126 / −0.027 | 0.84 | 0.875 (0.940) | 0.900 (0.985) | 0.825 (0.938) | 0.950 (0.990) |
| 30 | +0.154 / +0.042 | 0.67 | 0.800 (0.920) | 0.900 (0.953) | 0.850 (0.935) | 0.875 (0.993) |

Accuracy is leave-one-replicate-out accuracy of the nearest-centroid classifier, with AUC in parentheses; every accuracy in the table had a label-permutation $p \leq 0.0015$ (2,000 permutations). Smoothed: direct quadratic 11-sample Savitzky–Golay second derivative of position; model: central difference of the velocity stored in the model output. Median acceleration is the median over simulations of the mean acceleration toward the nearest neighbour below the window (smoothed estimate; negative values mean acceleration away). Encounter p: Mann–Whitney test of the fraction of samples below the window. Close-encounter set: encounter frequency, mean acceleration toward the neighbour, difference from the band 16 mm beyond the window and fraction of samples accelerating away. Closest approach per simulation: 2.3–6.1 mm (median 3.2 mm) with avoidance off and 3.9–9.1 mm (median 6.7 mm) with avoidance on; 19 of 20 and 1 of 20 simulations went below 6 mm; accuracy 0.925 (AUC 0.975, $p < 0.001$). Fraction of samples below 6 mm: 0.850 (AUC 0.950). Swarm-level summaries in the same code: 0.450 ($p = 0.74$); with speed variability and turning rate added, 0.575 ($p = 0.28$). The pre-specified analysis in the main text (primary estimator, five features, 14 mm) gave 0.650 for the close-encounter features and 0.675 with the swarm-level summaries.

**Table S8.** Honeybee input–output test: sensitivity to the selection rule (independent implementation; lags in samples, 100 noise realisations per trial and condition).

| Window (s) | Minimum r | Trials | Median lag (samples) | Bird, 5 $px\ s^{-1}$ | Drone, 5 $px\ s^{-1}$ | Bird, 25 $px\ s^{-1}$ | Drone, 25 $px\ s^{-1}$ |
| --- | --- | --- | --- | --- | --- | --- | --- |
| 3 | 0.65 | 24 | 19 | 0.877 | 0.989 | 0.989 | 1.000 |
| 3 | 0.70 | 23 | 16 | 0.870 | 0.988 | 0.987 | 1.000 |
| 3 | 0.75 | 22 | 19 | 0.900 | 0.993 | 0.991 | 1.000 |
| 3 | 0.80 | 17 | 16 | 0.908 | 0.996 | 0.992 | 1.000 |
| 3 | 0.85 | 12 | 15.5 | 0.895 | 0.991 | 0.994 | 1.000 |
| 4 | 0.65 | 22 | 17 | 0.863 | 0.982 | 0.982 | 0.995 |
| 4 | 0.70 | 16 | 16 | 0.853 | 0.976 | 0.975 | 0.990 |
| 4 | 0.75 | 13 | 15 | 0.871 | 0.968 | 0.967 | 0.992 |
| 4 | 0.80 | 10 | 14.5 | 0.860 | 0.966 | 0.951 | 0.987 |
| 4 | 0.85 | 9 | 15 | 0.880 | 0.951 | 0.953 | 0.993 |
| 6 | 0.65 | 9 | 15 | 0.889 | 0.999 | 0.997 | 1.000 |
| 6 | 0.70 | 7 | 15 | 0.920 | 1.000 | 1.000 | 1.000 |
| 6 | 0.75 | 6 | 13.5 | 0.953 | 1.000 | 1.000 | 1.000 |
| 6 | 0.80 | 4 | 17 | 0.978 | 1.000 | 1.000 | 1.000 |
| 6 | 0.85 | 1 | 2 | – | – | – | – |

Recovery is the mean fraction of realisations in which the lag was detected and fell within one 60 Hz frame of the clean reference. Bird: Galileo bird residuals; drone: Galileo hovering-drone residuals. At 6 s and $r \geq 0.85$ only one trial was accepted and no recovery was computed. The 4 s, $r \geq 0.75$ row is the primary rule applied with the estimator without smoothing, which accepted 13 trials (the 12 of the main analysis and trial 50) and gave the same lag as the main analysis in 9 of the 12 shared trials (trials 1, 25 and 27 differed). Negative control (these 13 trials, 25 px $s^{-1}$, 200 realisations per trial): with the true stimulus the lag was detected in every realisation and recovered in 0.971 (bird) and 0.992 (drone); with a stimulus segment from the same trial at least 2 s away, or from a different trial, it was detected in none. Lags convert to milliseconds as 8.33 ms per sample at the assumed 120 Hz and 20 ms per sample at 50 Hz.

## *Supplementary Methods S2. Pigeon data and ecological contrast*

The pigeon dataset contains 111,298 individual-time rows from 43 GPS-recorded flights sampled at 5 Hz: 27 flights pursued by a GPS-tagged RobotFalcon and 16 control flights (Sankey et al., 2021; Papadopoulou et al., 2022a, 2022b). The 628 pigeon-by-flight tracks come from 34 birds flown in five configurations. Configurations 1–4 are four separate small flocks of 10, 8, 8 and 8 pigeons (7–10 birds per flight), with no bird in more than one of them, and give four independent small-flock contrasts. Configuration 5 is a large flock drawn from the same 34 birds (28–34 per flight) and is not a fifth independent replicate. The file of simulated model output (maneuver_outcomes.csv) was not used.

### *S2.1 Pigeon GPS trajectories*

Longitude and latitude were converted to a local metric tangent plane centred on each flight's median position. At each 0.2 s step, a group frame was kept when position and heading were available for at least 80% of recorded members and at least four birds. We computed polarization, horizontal root-mean-square (RMS) flock radius around the centroid, median nearest-neighbour distance and median speed, and summarised each flight by its median over eligible frames. A flight was used only if it had at least 25 eligible frames (5 s), so that summaries of 0.6–4.2 s did not carry the same weight as summaries of up to 76 s; results without this rule and with a 10 s rule are given in Supplementary Table S4. Within each configuration, flight summaries were averaged by condition to form predation-minus-control contrasts, reported separately for the small flocks (Configurations 1–4) and the large flock (Configuration 5).

In each retained predation flight, the exploratory proximity landmark was the eligible frame with the smallest median bird-to-predator distance; it is objective but is not an annotated attack onset. Means over $[-2, -1]$ s or $[-4, -1]$ s before the landmark were compared with means over $[+1, +2]$ s or $[+1, +4]$ s after it, requiring at least 80% of the expected 5 Hz samples on each side (5 of 6 samples for the short window, 13 of 16 for the long window). The short comparison kept 13 flights from five configurations (closest approach 1.94–60.15 m, median 8.74 m) and the long comparison five flights from four configurations. Coverage selection and 200 ms sampling rule out any inference about reaction latencies of milliseconds.

## *Supplementary Results S2. Pigeon predation and control*

### *S2.2 Pigeon flights under predation and control*

Of 43 pigeon flights, 42 had eligible group frames under the $\geq 80\%$ coverage rule (predation flight 33 had none), and 35 met the 5 s minimum (14 of 16 control and 21 of 26 predation flights). The seven excluded flights contributed 3–21 eligible frames (0.6–4.2 s) each, among them a predation flight with an RMS radius of 56.6 m and two of the four large-flock control flights (Figure S3). The same 34 pigeons were flown repeatedly, so flights are not independent replicates.

In the four separate small flocks, pursuit lowered speed in every flock (median $-3.11$ m $s^{-1}$, 95% bootstrap interval $-4.51$ to $-1.42$ m $s^{-1}$; stratified permutation $p = 0.003$) and lowered polarization slightly but consistently (by 0.0004–0.0031; $p = 0.02$). RMS radius and nearest-neighbour distance increased in three of the four flocks (medians $+0.45$ m and $+0.19$ m), but not distinguishably from zero (p

= 0.17 and 0.24; Figure S3, Supplementary Table S4). In the large flock (two control and four predation flights), pursuit raised speed (+2.07 m $s^{-1}$) and slightly reduced radius (−0.36 m) and nearest-neighbour distance (−0.10 m), with no change in polarization (−0.0002); none of these contrasts was distinguishable from zero (exact permutation $p$ = 0.27–0.93; the smallest attainable $p$ is 0.07). Without the minimum-duration rule, short flights dominated the configuration means, and the large flock appeared to reverse sign on all four metrics; a 10 s rule left the pattern unchanged (Supplementary Table S4). With mixed models that included wind, Sankey et al. (2021) attributed the lower alignment of pursued flocks to splits during close predator approaches and found that pursuit slowed small flocks more than large ones (condition-by-flock-size interaction −1.52 m $s^{-1}$, $p < 0.001$; large flocks −0.49 m $s^{-1}$, $p = 0.063$). Our results for the small flocks agree with theirs. The speed increase in the large flock rests on two control flights, is not adjusted for wind and was not found in their model, so we do not treat it as a finding.

In the exploratory proximity analysis, the 13 flights of the [−2, −1] s versus [+1, +2] s comparison showed median post-minus-pre changes of +0.0046 in polarization, +0.26 m in radius, −0.007 m in nearest-neighbour distance and +6.52 m $s^{-1}$ in speed; the five flights of the [−4, −1] s versus [+1, +4] s comparison showed +0.0189, +0.39 m, +0.51 m and +9.21 m $s^{-1}$. Closest approach happens during an ongoing pursuit and does not mark an external attack onset, so these contrasts describe pursuit kinematics, not reaction latencies.

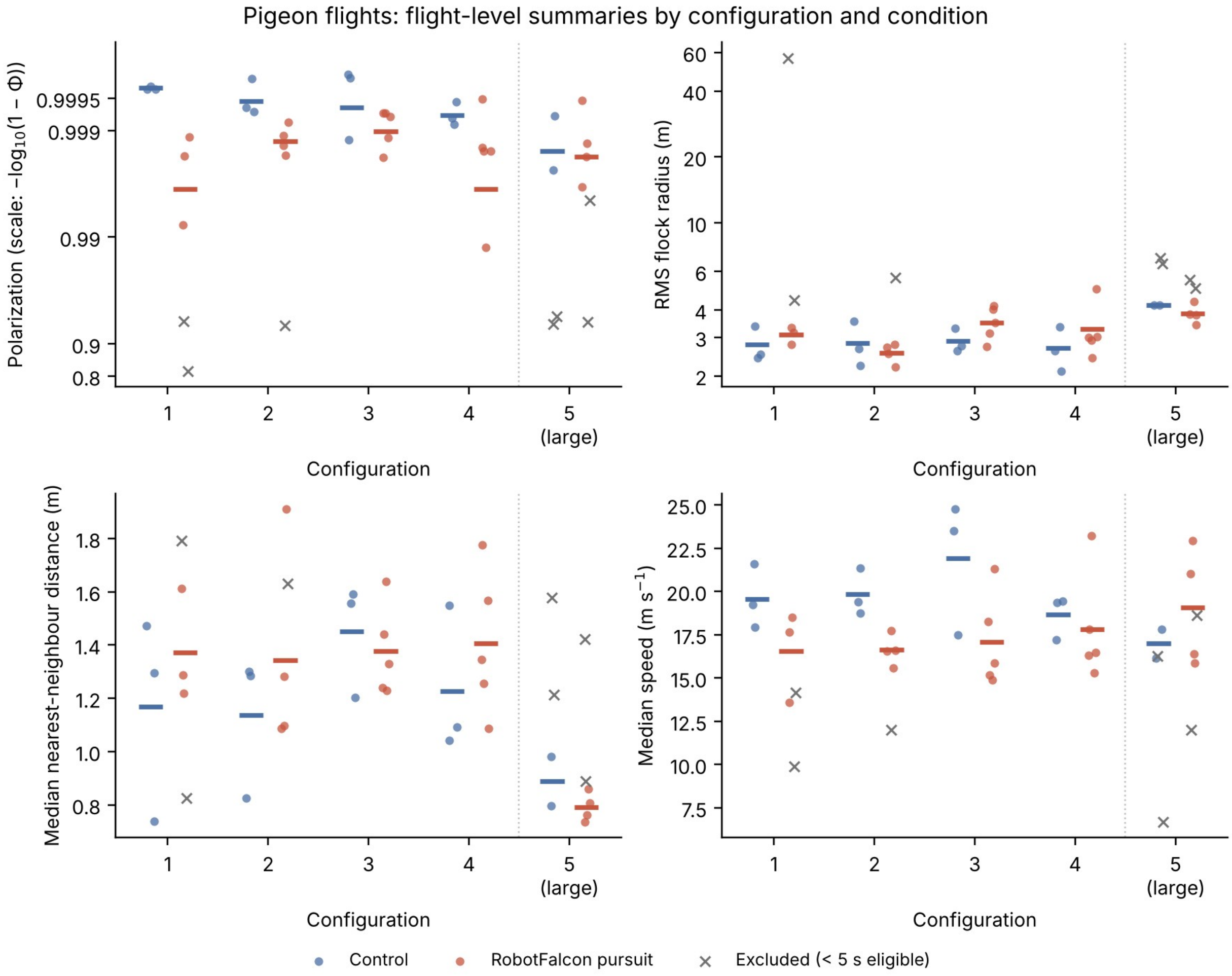

**Figure S3.** Pigeon flights. Points are flight-level medians across eligible frames for control (blue) and RobotFalcon pursuit (red) flights in the four mutually disjoint small configurations (1–4; 10, 8, 8 and 8 pigeons) and the large configuration (5), which reuses all 34 individuals and is not an independent replicate. Bars mark condition means of the retained flights; crosses mark flights excluded for having fewer than 5 s of eligible frames. Polarization is plotted on a $-\log_{10}(1 - \Phi)$ scale and radius on a logarithmic scale.

## *Supplementary Methods S3. Image processing and drone-show analysis*

### *S3.1 Detection and tracking*

Frames were decoded to greyscale with FFmpeg and high-pass filtered by subtracting a Gaussian blur ($\sigma = 6$ px), and the temporal median of the filtered stack was subtracted to remove fixed structure. The timestamp band ($x \geq 180$ px, $y \geq 485$ px) and a 3 px border were masked. A matched filter for point sources (Gaussian, $\sigma = 0.8$ px) was applied, and pixels above 10 robust standard deviations ($1.4826 \times$ median absolute deviation) were grouped into connected components of at least 2 px. Detections were linked by greedy nearest-neighbour assignment with constant-velocity prediction, a gate of 10 px $\text{frame}^{-1}$ scaled by $\text{gap}^{0.75}$ and gaps of up to 6 frames. Tracks were analysed if they had at least 60 detections, a straightness (net displacement divided by path length) of at least 0.7 and a median signal-to-noise ratio of at least 30. Agreement with a published track was the fraction of its points within 4 px of one of our detections on the same frame.

### *S3.2 Brightness flicker*

Flux was measured on the raw frames in a 3 px radius aperture around each detection, after subtracting the median of an annulus 4–7 px from the centre. The Boson camera periodically freezes its output during flat-field correction; frames in which the object moved less than 0.05 px for six or more consecutive frames were flagged as freezes (the codec repeats the last frame for at most four frames), and the longest freeze-free run of each track was analysed. The light curve was linearly detrended, high-passed by subtracting a 31-frame (0.5 s) moving average, trimmed by 31 frames at each end and analysed with a Hann-windowed periodogram between 1 and 29 Hz. The same procedure was applied to four control apertures displaced by ±15 px in x and y, which follow the object through the same frames but sample empty sky; their mean spectrum gives the background at each frequency. We report the peak frequency and its power relative to the median power in the band and to the control spectrum at the same frequency. At 60 frames $s^{-1}$ the Nyquist frequency is 30 Hz, and the HEVC key frame every five frames leaves a compression signature at 12 Hz. Flicker statistics for all eleven candidate tracks are listed in Supplementary Table S1.

### *S3.3 Silhouette oscillation*

A flapping bird changes its projected shape as well as its brightness. For each frame along a published track, we took a 15 × 15 px box around the interpolated position, subtracted the median of the box border and defined the silhouette as the pixels above half the peak value that were connected to the brightest pixel. Silhouette area and elongation (the square root of the eigenvalue ratio of the intensity-weighted second-moment matrix) were analysed with the same spectral procedure as the flux. Because the threshold scales with the peak, the silhouette area is not a rescaled flux; it measures how the bright region is distributed.

### *S3.4 Group detection and collective metrics*

Tracks visible at the same time were examined as possible groups. Velocities were estimated with a Savitzky–Golay filter (11 frames, quadratic; Savitzky & Golay, 1964) after linear interpolation of gaps of up to 6 frames. For frames with all members present, we computed the polarization $\Phi = |N^{-1} \Sigma v_i/|v_i||$, the circular standard deviation of each heading, the mean and coefficient of variation (CV) of each pairwise distance, and directional correlation functions $C_{ij}(\tau) = \langle u_i(t) \cdot u_j(t + \tau) \rangle$ for $|\tau| \leq 20$ frames, whose peak delay identifies leader–follower relations during turns (Nagy et al., 2010). Route following was measured from the distance between each position of one member and the nearest point on the other's path; a median below 4 px with a consistent time offset means that one member flew through points the other had occupied earlier.

### *S3.5 Drone-show analysis*

Six 60 s windows were analysed: camera 4 from 09:21:02, 09:24:02, 09:26:02 and 09:29:02 UTC, and camera 3 from 09:21:02 and 09:26:02 UTC. Because formations contain several hundred closely spaced sources that can hold still for long periods, detection followed Supplementary Methods S3.1 without the temporal-median step and with intensity-weighted centroids. Tracks were built by optimal frame-to-frame assignment (Kuhn, 1955) with constant-velocity prediction, a gate of 2.5 px and gaps of up to 4 frames. For tracks of at least 300 frames we computed velocities (Savitzky–Golay, 21 frames) and, every third frame, the polarization of the moving drones (speed > 3 px $s^{-1}$). A movement onset was the first frame of a run of at least 30 frames above 1.5 px $s^{-1}$ (15-frame derivative) after at least 30 still frames, and onsets within 15 frames of each other formed a transition. For transitions with at least 10 drones and at least 1 s from the window edges, we report the spread of onset times and the Spearman correlation between onset time and distance from the first drone to move; because the derivative is centred, these describe the choreography, not reaction latencies.

Brightness flicker was measured on drones that hovered (median speed $< 2$ px $s^{-1}$), were isolated (no other source within 9 px) and were tracked for at least 600 frames, with the photometry and sky controls of Supplementary Methods S3.2. To compare birds and drones on equal terms, one line test was applied to both: light curves (at most the first 600 frames) were detrended, high-passed with a zero-phase fourth-order Butterworth filter at 1 Hz and analysed with a Hann periodogram, and the strongest peak between 2.5 and 29 Hz was expressed relative to the local continuum (the running median over ±1.5 Hz, excluding ±0.2 Hz, divided by $\ln 2$). It was compared with the heuristic independent-bin reference $\ln(N/0.01)$ for $N$ frequency bins and with an empirical false-alarm level from sky apertures (Section 4.5). The RMS modulation in the same band divided by the mean flux gave the modulation depth. Finally, every window was searched for candidate disruptions: drones whose velocity differed from the median of their six nearest neighbours by more than 6 px $s^{-1}$ for at least 1 s.

## *Supplementary Results S4. Image evidence and estimator sensitivity*

### *S4.1 Published-track recovery*

The pipeline found 55, 6, 9, 278 and 4 tracks in the five clips; most of the 278 in flyer4 were short fragments or slow, extended features resembling drifting cloud. Eleven tracks met the analysis criteria, and each published track coincided with one of them over its whole length: all published points lay within 4 px of our detections, with median offsets of 0.59–0.96 px (Table S9). Six further tracks were found: a second, slower object in flyer1 (T6) visible for 16 s alongside the published bird, a fast 1.1 s transit in flyer1 (T52), the flyer5 bird before a 0.1 s camera freeze (T0), and three objects moving together at the bottom right of flyer3 (T3–T5; Figure S4a, b). In the raw crops (Figure S4c), every published object is a compact warm source of 2–21 px (median silhouette area) against a cold sky, with no trail or extended structure.

**Table S9.** The five Galileo Project flyer clips and the published track in each.

| Clip | Cam | Mid-track time (UTC) | Sun elev. | Points | Within 4 px (median offset) | Freeze-free record (s) | Flicker peak (Hz) | Peak / median | Peak / sky control | Silhouette-area peak (Hz) |
| --- | --- | --- | --- | --- | --- | --- | --- | --- | --- | --- |
| flyer1 | 5 | 2026-09-20 00:20 | +15.7° | 925 | 100% (0.96 px) | 18.25 | 3.37 | 807 | 354 | 3.36 |
| flyer2 | 1 | 2026-09-23 01:15 | +3.7° | 333 | 100% (0.78 px) | 5.72 | 4.48 | 593 | 2,567 | 4.62 |
| flyer3 | 1 | 2026-09-23 01:47 | −2.7° | 397 | 100% (0.75 px) | 6.72 | 10.03 | 168 | 2,124 | 10.14 |
| flyer4 | 1 | 2026-02-02 15:15 | +5.5° | 366 | 100% (0.59 px) | 7.20 | 3.89 | 52 | 35 | 3.77 |
| flyer5 | 1 | 2026-02-05 15:14 | +5.9° | 123 | 100% (0.80 px) | 2.27 | 4.05 | 42 | 167 | 3.64 |

Cam, camera number; Points, number of points in the published track. Times are mid-track (UTC); solar elevation computed for Las Vegas (36.17° N, 115.14° W). "Within 4 px" is the fraction of published track points within 4 px of our detections on the same frame, with the median offset. Flicker statistics refer to the longest freeze-free run; "peak / sky control" is the power at the peak frequency divided by the mean power of four empty-sky apertures at ±15 px at the same frequency. Silhouette-area peak: peak frequency of the area above half maximum (Supplementary Methods S3.3).

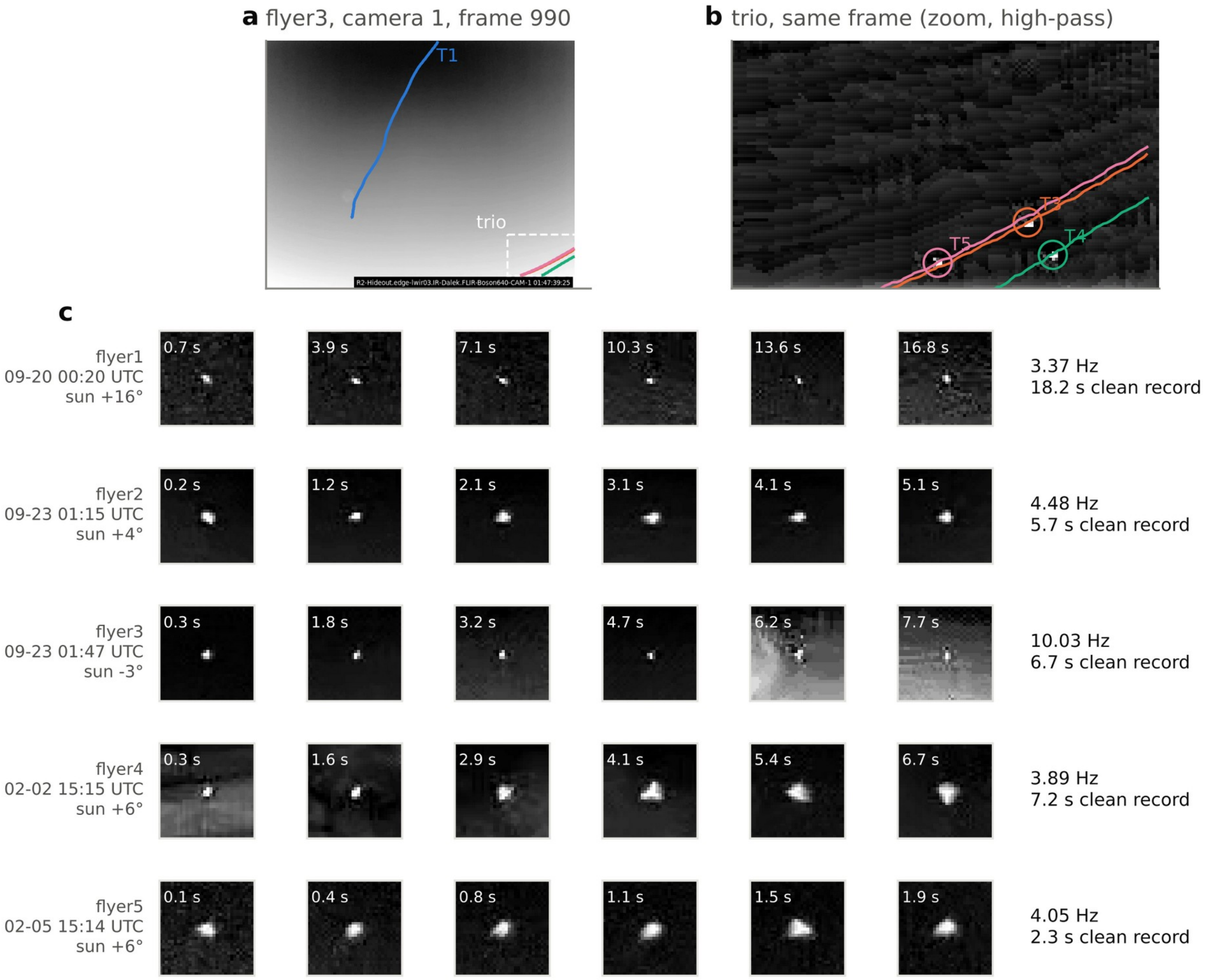

**Figure S4.** The five Galileo Project flyer clips. (a) Frame 990 of flyer3 (camera 1) with the published track (T1, blue) and the three co-moving objects found in the same clip (T3–T5); the box marks the zoom in (b). (b) The trio in the same frame after spatial high-pass filtering; circles mark the three objects. (c) Six $32 \times 32$ px crops of the raw frames along each published track (time since the first crop shown), with the dominant brightness-flicker frequency and the length of the freeze-free record on which it was measured. Each crop is contrast-stretched independently. Times are mid-track UTC; solar elevations are approximate (Table S9).

### *S4.2 Brightness flicker*

All five published objects flickered at a single dominant frequency: 3.37 Hz (flyer1), 4.48 Hz (flyer2), 10.03 Hz (flyer3), 3.89 Hz (flyer4) and 4.05 Hz (flyer5), reproducing the 3.4–10.0 Hz range reported by Haqq-Misra et al. (2026). The peaks were 42–807 times the median power of each spectrum and 35–2,567 times the power of the empty-sky control apertures at the same frequency (Table S9, Figure S5), supporting an object-associated oscillation rather than a shared sky or instrumental line; these controls cannot exclude every object-dependent imaging artefact. The control spectra showed only a weak 12 Hz compression signature (1.1–3.9 times their median), and no object peak fell at 12 Hz. These frequencies lie within the range of flapping flight in small to medium-sized birds (Pennycuick, 2001; Bruderer et al., 2010).

Two details matter when flicker is compared between objects. In flyer5, the same bird measured before a camera freeze (T0) peaked at 7.64 Hz, close to the second harmonic of the 4.05 Hz fundamental found after the freeze, where the second-strongest peak was at 8.11 Hz; the dominant frequency can therefore lock onto a harmonic. Among the additional objects, trio members T3 and T5 in flyer3 flickered at 14.1 and 16.9 Hz on short records (1.6 and 1.5 s; 12 and 105 times the controls), whereas T4 showed no peak above the controls (1.4 times; Supplementary Table S1).

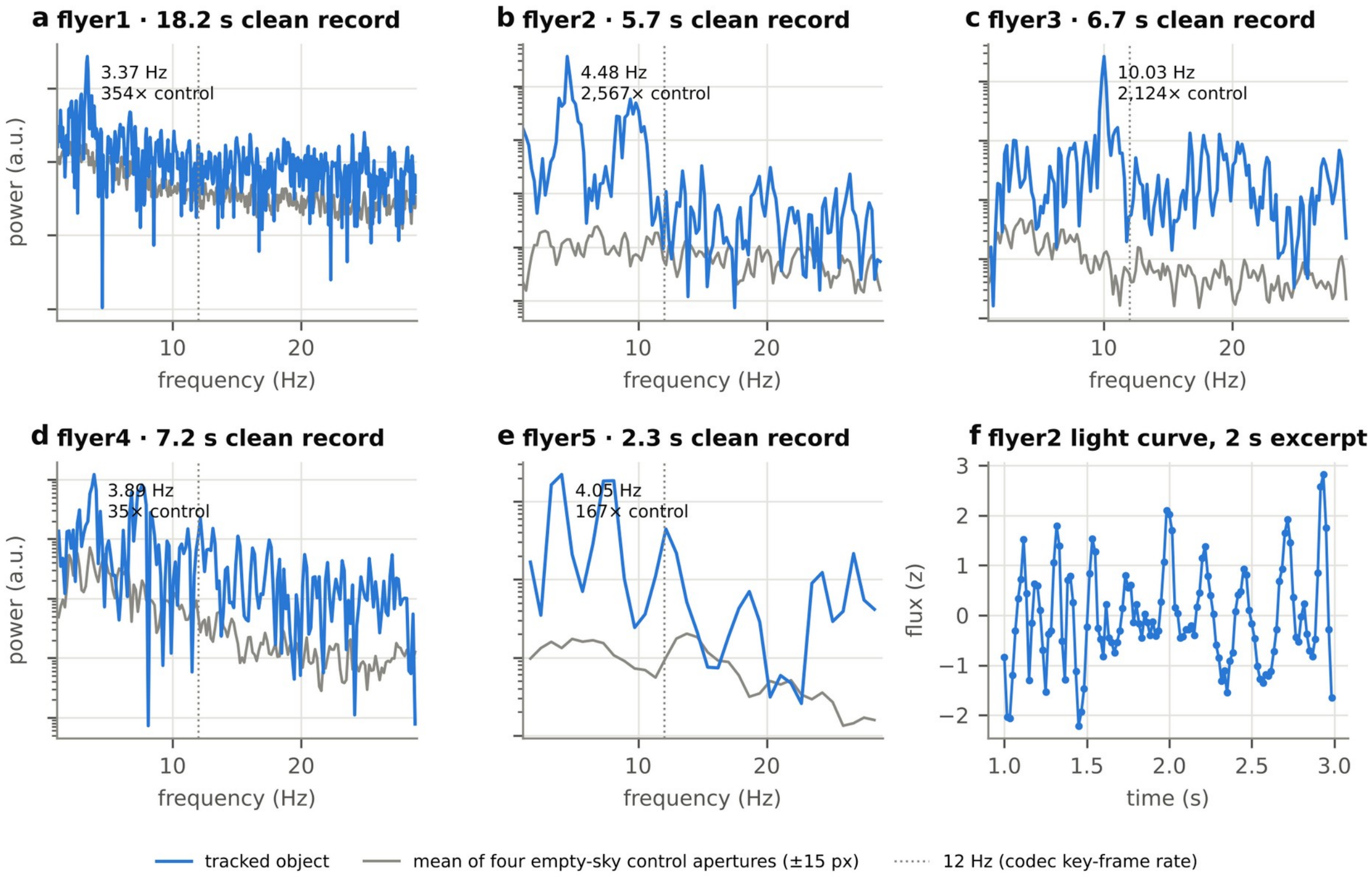

**Figure S5.** Brightness-flicker spectra of the five published tracks (blue) and of four empty-sky control apertures offset by ±15 px (grey, mean), computed on the longest freeze-free run of each track. Labels give the peak frequency and its power relative to the controls at that frequency. The dotted line marks 12 Hz, the key-frame rate of the HEVC encoding. (f) A 2 s excerpt of the flyer2 light curve (detrended, high-passed and standardized).

### *S4.3 Silhouette oscillation*

In all five clips the silhouette area oscillated at the flicker frequency: 3.36, 4.62, 10.14, 3.77 and 3.64 Hz against 3.37, 4.48, 10.03, 3.89 and 4.05 Hz, each pair within one frequency bin of the shorter record (Figure S6c). In the three best-resolved objects (median silhouette 11–21 px), silhouette elongation also peaked near the flicker frequency (4.40, 3.61 and 3.64 Hz in flyer2, flyer4 and flyer5). In flyer4 the cycle can be followed by eye (Figure S6a): over about 15 frames the silhouette changes from an extended, triangular outline to a compact blob and back, while brightness and area rise and fall together (Figure S6b). Brightness and area come from the same 15 × 15 px patch and are not independent measurements, but because the threshold scales with the peak pixel, the joint cycle of shape and elongation is additional morphological evidence of flapping wings and supports confounder exclusion (E3) for all five clips.

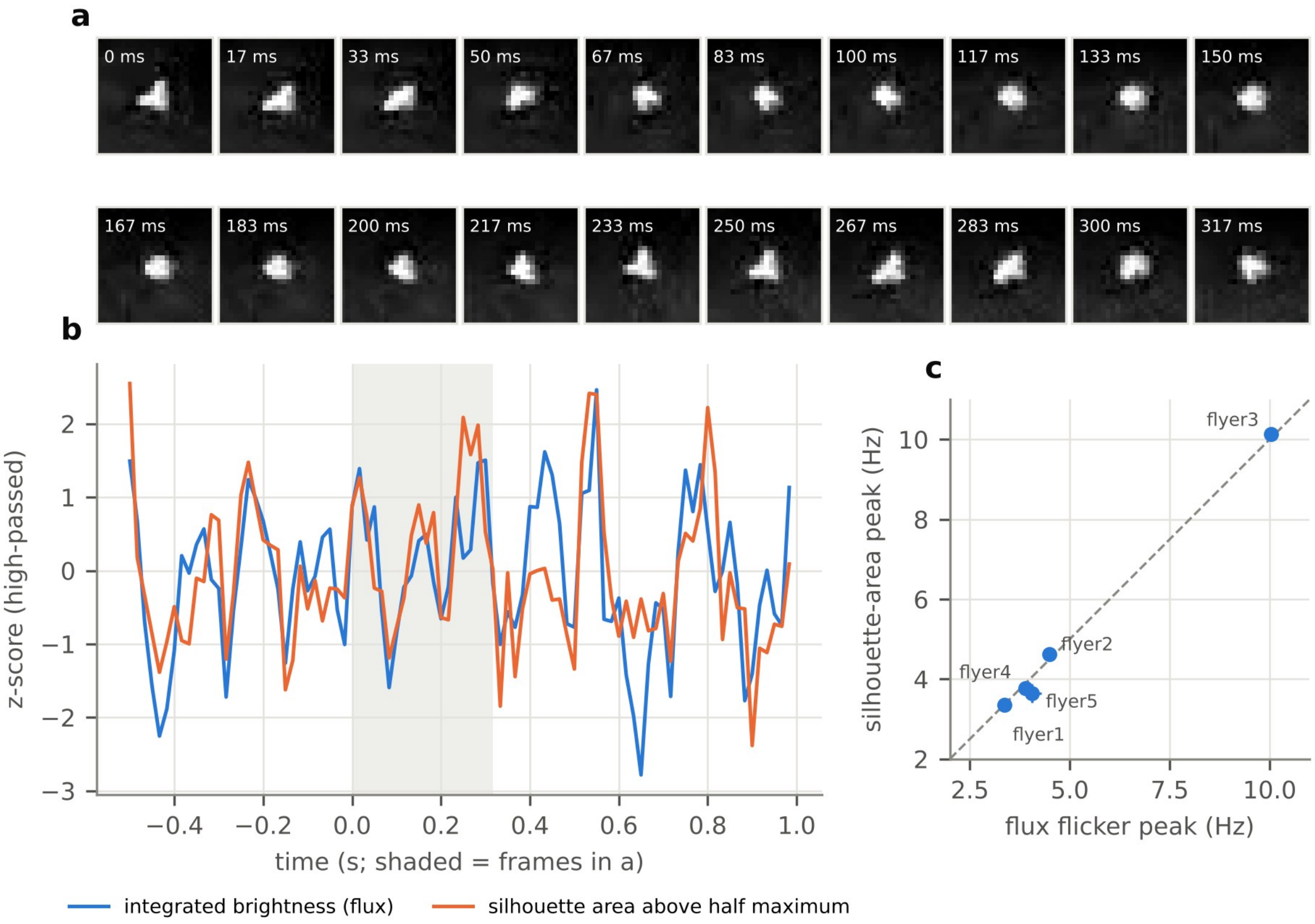

**Figure S6.** Wingbeat silhouette. (a) Twenty consecutive frames (333 ms) of the flyer4 bird in $24 \times 24$ px crops; the silhouette alternates between an extended outline and a compact blob with a period of about 15 frames ($\approx 4$ Hz). (b) Integrated brightness and silhouette area above half maximum for the same bird over 1.5 s (both high-passed and standardized); shading marks the frames shown in (a). (c) Peak frequency of the silhouette-area oscillation against peak frequency of the brightness flicker for the five published tracks; dashed line, identity.

### *S4.4 Coordinated motion without disruption*

Three sets of co-visible objects occurred (Table S10). Two were independent: in flyer1 the published bird and T6 flew 392 px apart on headings that differed by more than 120° (polarization 0.446), and in flyer3 the published bird T1 and the trio crossed different parts of the field on nearly opposite headings (polarization 0.341). The third was a genuine group: T3, T4 and T5 in flyer3, visible together for 65 frames (1.08 s), flew straight at 66–80 px $s^{-1}$ on headings of 26–31° (circular standard deviations 0.9–2.7°; polarization 0.999; Figure S7). T5 flew through the points T3 had occupied 25 frames (0.42 s) before, at a median distance of 1.7 px, while T4 flew a parallel line about 14 px from T3 and closed in on the other two (T4–T5 separation from about 48 to 32 px). Recorded with the Sun 2.7° below the horizon, the members are small and two of them flicker at 14–17 Hz; they could be small birds or bats (Hedenström & Johansson, 2015).

Because the trio flew straight, its directional correlation functions were flat ($C_{ij}(\tau) \geq 0.99$ for all $|\tau| \leq 20$ frames), so leadership in the sense of Nagy et al. (2010) could not be identified; the only directed relation is route following, with T5 behind T3. Most importantly for T3, nothing disrupted the group while it was in view: no member was deflected, lost or added before the three left the frame.

**Table S10.** Co-visible objects in the five clips.

| Configuration | Joint record (s) | $\Phi$ | Mean headings (deg) | Heading circ. SD (deg) | Separations (px) | Separation CV | Route following |
|---|---|---|---|---|---|---|---|
| flyer3 trio T3, T4, T5 | 1.08 | 0.999 | 28 / 31 / 26 | 2.3 / 0.9 / 2.7 | 14.1 / 33.2 / 38.9 | 0.13 / 0.03 / 0.13 | T5 on T3's route, 1.7 px, 0.42 s behind |
| flyer3 T1 with T3 | 1.60 | 0.341 | −114 / 26 | 5.7 / 4.1 | 418 | 0.06 | none |
| flyer1 T5 with T6 | 16.17 | 0.446 | −60 / 174 | 18.4 / 6.2 | 392 | 0.18 | none |

$\Phi$, polarization. Headings are measured counter-clockwise from the image x axis with y pointing up. Separations and their coefficients of variation (CV) are listed for the pairs T3–T4, T3–T5 and T4–T5. Route following: median distance from one member's positions to the other's path and the time offset at which it passed the same points.

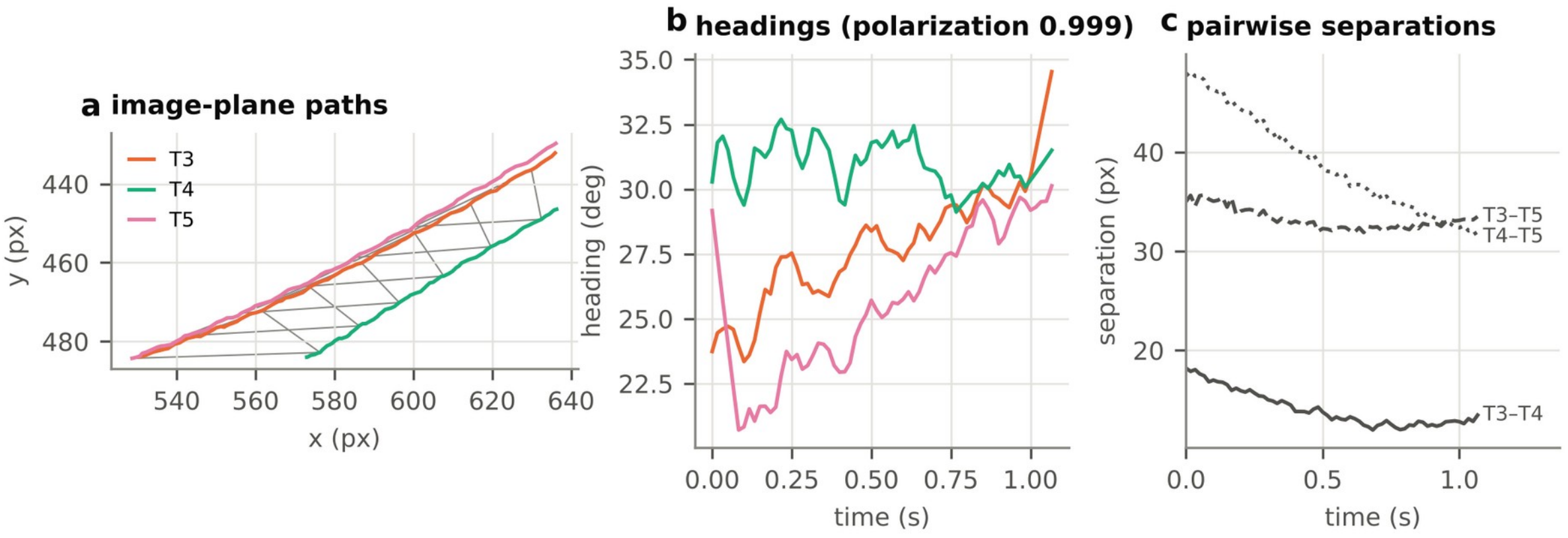

**Figure S7.** The flyer3 trio. (a) Image-plane paths of T3, T4 and T5 (y increases downward); grey lines join simultaneous positions every 0.2 s (equal axis scales). (b) Headings during the 65 frames (1.08 s) in which all three were visible. (c) Pairwise separations.

### *S4.5 Estimator sensitivity and finite-record equivalence*

Estimator choices changed T3 features substantially (Supplementary Tables S2–S3, Supplementary Figure S1). With the rotation sign reversed, the biological generator's median spatial slot exchange was 0.500 at $n = 3$, against 0.000 in the frame aligned with the mean group heading. The causal derivative, unlike the centred one, which uses up to five future frames (83 ms), moved threshold-crossing latencies in both directions (generator A from 16.7 to 37.5 ms and generator B from 56.3 to 41.7 ms at $n = 3$) and registered crossings in the non-deflected members of all 30 scripted trajectories at $n = 3$, which by construction do not react (3 of 30 with the centred derivative). Generator A's faster second response was itself a programmed rule, an example of state dependence rather than learning. The open-loop replay matched generator A's trajectories with a maximum coordinate difference of zero over all 600 frames at both group sizes: over a single finite record, a state-dependent feedback trajectory and a lookup table indexed by time cannot be told apart (Proposition 1), and they diverge only under a perturbation not used to build the table, or when the table is excluded by a declared complexity bound (Schwarz, 1978; Duran, Eldadi, & Loeb, 2026). Because event onsets were given to the estimators and the A update was hard-coded, the synthetic labels cannot validate blind classification, and we report no classifier accuracy.

### *Supplementary Methods S5. Criterion sensitivity for the five-state script*

The simulation uses seed 20261107 and 4,000 independent records at each $N = 20$, 30 and 50. Each observation is in units of the generating noise standard deviation: $y_i = 2 \exp[-\min(i - 1, 4)/3] + e_i$, $e_i \sim N(0,1)$. The fixed model has five counter-indexed state means, with states 1–4 each observed once and the fifth repeated. The exponential model is $a + b \exp[-(i - 1)/\lambda]$. Maximum-likelihood fits profile $\lambda$ over the 60-point log-spaced grid from 0.1 to 300 used in the disruption-count simulations; both models estimate residual variance. $\Delta AIC = N \ln(RSS_{fixed}/RSS_{curve}) + 4$ and $\Delta BIC = N \ln(RSS_{fixed}/RSS_{curve}) + 2 \ln N$. We report thresholds $> 0$ and $> 6$ where indicated; the same numerical threshold does not imply equal calibration across criteria.

For Bayesian comparisons, coefficients conditional on $\sigma^2$ have independent $N(0, s^2\sigma^2)$ priors and $\sigma^2 \sim$ inverse-gamma(shape 2, scale 2). The exponential time constant has equal prior mass on the 60 grid points. We use $s = 3$ as a reporting reference and $s = 1$ and 10 as sensitivity analyses; no prior is tuned to the results. Marginal likelihoods integrate coefficients and variance analytically and sum over $\lambda$. With $X$ the design matrix, $C = I + s^2XX'$ and $q = y'C^{-1}y$, $\log p(y|X) = \log \Gamma(2 + N/2) - \log \Gamma(2) + 2 \log 2 - (2 + N/2) \log(2 + q/2) - (N/2) \log(2\pi) - ½ \log|C|$. $BF_{curve,fixed} > 20$ is a descriptive evidence threshold, not a C3 criterion.

Exact LOO uses $\log p(y_i|y_{-i}) = \log p(y) - \log p(y_{-i})$, including reweighting $\lambda$ for each omitted observation; no full-data choice of $\lambda$ is carried into a fold. A direct case-deletion calculation checked the precision-matrix implementation to numerical tolerance $10^{-9}$. The unregularised script has no estimate for a singleton state when its sole observation is omitted, so classical maximum-likelihood LOO across all events is undefined. Proper priors make Bayesian LOO well-defined, but singleton predictions remain prior-sensitive. We report $\Delta elpd = \Sigma_i [\log p_{curve}(y_i|y_{-i}) - \log p_{fixed}(y_i|y_{-i})]$ and the descriptive standard error $\sqrt{[N\ var(d_i)]}$. The fraction with $\Delta elpd > 2$ SE is not a calibrated type-I error rate for this non-exchangeable state design. LOO predicts another response within the same input schedule; it does not test transfer to a novel disruption (Vehtari et al., 2017).

### *Table S11. Paired criterion sensitivity on simulated five-state-script records*

| N | s | $\Delta BIC > 6$ | $\Delta AIC > 6$ | $BF > 20$ | $\Delta elpd > 0$ | $\Delta elpd > 2$ SE |
|---|---|---|---|---|---|---|
| 20 | 1 | 10.1% | 2.9% | 2.6% | 91.6% | 12.7% |
| 20 | 3 | 10.1% | 2.9% | 17.1% | 91.9% | 23.2% |
| 20 | 10 | 10.1% | 2.9% | 91.0% | 98.4% | 40.0% |
| 30 | 1 | 27.7% | 2.8% | 2.1% | 92.1% | 7.2% |
| 30 | 3 | 27.7% | 2.8% | 16.2% | 92.8% | 11.6% |
| 30 | 10 | 27.7% | 2.8% | 91.6% | 98.7% | 18.7% |
| 50 | 1 | 53.6% | 2.9% | 2.9% | 91.5% | 2.9% |
| 50 | 3 | 53.6% | 2.9% | 13.2% | 92.5% | 3.4% |
| 50 | 10 | 53.6% | 2.9% | 90.8% | 99.2% | 6.7% |

Each fraction uses 4,000 records; the maximum binomial Monte Carlo standard error is 0.79 percentage points (a maximum approximate 95% half-width of 1.55 points). These intervals describe simulation precision only. Lower AIC ($\Delta AIC > 0$) favoured the curve in 73.4%, 76.4% and 80.1% of records at $N = 20$, 30 and 50. AIC and BIC do not depend on the prior scale and are therefore repeated across rows; the BIC fractions agree within Monte Carlo error with the independent disruption-count simulations of Supplementary Table S6 (0.517 at $N = 50$). The likelihood-fit models and the proper-prior Bayesian models are different comparison procedures and should not be presented as interchangeable tests of learning.